\documentclass[a4paper,fleqn]{cas-sc}

\usepackage[authoryear]{natbib}
\usepackage{booktabs}
\usepackage{tabularx}
\usepackage{array}
\usepackage{lineno}

\usepackage{placeins}

\usepackage{float}

\usepackage{needspace}

\def\tsc#1{\csdef{#1}{\textsc{\lowercase{#1}}\xspace}}
\tsc{WGM}
\tsc{QE}

\usepackage{amsmath,amssymb,amsthm}
\usepackage{enumitem}
\hypersetup{colorlinks=true,linkcolor=blue}
\newtheorem{theorem}{Theorem}

\newtheorem{lemma}[theorem]{Lemma}
\newtheorem{corollary}[theorem]{Corollary}
\theoremstyle{definition}
\newtheorem{definition}[theorem]{Definition}

\newcommand{\vx}{\mathbf{x}}
\newcommand{\vg}{\mathbf{g}}
\newcommand{\vp}{\mathbf{p}}
\newcommand{\vd}{\mathbf{d}}
\newcommand{\vn}{\mathbf{n}}

\newif\ifnotesw \noteswtrue

\begin{document}
\let\WriteBookmarks\relax
\def\floatpagepagefraction{1}
\def\textpagefraction{.001}
%\linenumbers
\shorttitle{}    

\shortauthors{}  

\title [mode = title]{BiGraFV: A K-Orthogonal Bipartite Graph Reduction for Scalable Fracture Flow and Reactive Transport Simulation}  

\author[1]{Collin R. Sutton}
\cormark[1]
\ead{Collin.Sutton@Mines.edu}

\credit{Conceptualization, Data curation, Formal analysis, Funding acquisition, Methodology, Software, Validation, Visualization, Writing – original draft, Writing – review \& editing}

\affiliation[1]{organization={Department of Geology and Geological Engineering, Colorado School of Mines},
                city={Golden},
%               citysep={}, % Uncomment if no comma needed between city and postcode
                state={Colorado},
                postcode={80401}, 
                country={U.S.A.}}

\author[1,2]{Alexis Navarre-Sitchler}

\credit{Conceptualization, Formal analysis, Funding acquisition, Project administration, Resources, Software, Supervision, Writing – review \& editing}

\author[1,2]{Jeffrey D. Hyman}

\credit{Conceptualization, Formal analysis, Project administration, Resources, Software, Supervision, Writing – review \& editing}

\affiliation[2]{organization={Earth and Environmental Sciences Division, Los Alamos National Laboratory},
                city={Los Alamos},
                state={New Mexico},
                postcode={87545}, 
                country={U.S.A.}}

\cortext[cor1]{Corresponding author}

\begin{abstract}
Three-dimensional discrete fracture network (DFN) models are used to simulate flow and transport in fractured geological media by explicitly resolving fracture geometry and connectivity with high-resolution computational meshes or by representing fractures and intersections as nodes and connecting pipes. High-resolution meshes can quickly become computationally infeasible with increasing numbers of fractures or the addition of coupled processes, while pipe-network representations are limited in the extension of their physics to other coupled processes. In this paper, we introduce the Bipartite Graph to Finite-Volume (\textsc{BiGraFV}) algorithm, which transforms a bipartite graph representation of a DFN into a cell-centered finite-volume discretization without conventional mesh generation. By treating each fracture as a control volume where mass exchange occurs only through fracture intersections and computing the geometric coefficients required for the resulting linear system, the algorithm both reduces the DFN to a computationally efficient graph representation while also generating a valid, K-orthogonal, two-point flux finite-volume mesh, that is fully compatible with existing legacy two-point-flux-based simulation frameworks capable of multiphase flow and multicomponent reactive transport (e.g., \textsc{FEHM}, \textsc{TOUGH}, \textsc{PFLOTRAN}). We demonstrate that \textsc{BiGraFV} reproduces fracture pressures, conservative tracer breakthrough predictions, and reactive transport trends compared to fully resolved DFN simulations, with some limitations. We show the scalability of the method via a flow simulation in a network containing 257,665 fractures, which prior to this method was impractical using a fully-resolved, meshed DFN representation. Across the simulations presented, the reduction in degrees of freedom of the \textsc{BiGraFV} approach reduces simulation times by one to nearly three orders of magnitude relative to the fully resolved DFN simulations.
\end{abstract}


\begin{highlights}
\item BiGraFV converts DFNs to finite-volume bipartite graphs without meshing
\item Graph pressure solutions match DFNs across stochastic ensembles
\item Graph reactive transport reproduces gypsum dissolution and calcite precipitation
\end{highlights}

% Keywords
% Each keyword is seperated by \seBiGraFVp
\begin{keywords}
Discrete fracture networks \sep
Bipartite graph \sep
Finite-volume method \sep
Reduced-order modeling \sep
Reactive transport 
\end{keywords}

\maketitle

% Main text
\section{Introduction}\label{intro}
Fractures are ubiquitous features in geological formations that influence fluid flow, solute transport, and geochemical reactions in the subsurface~\citep{Berkowitz2002,Berre2019,Viswanathan2022}. Natural fracture systems span a broad range of spatial scales, from microfractures to regional faults, and form complex networks that contribute to strongly heterogeneous and anisotropic hydraulic properties~\citep{Bonnet2001,Neuman2005,Vaezi2025}. In low-permeability formations, fractures provide preferential pathways for fluid and solute migration~\citep{Neretnieks1980,Tsang1987,Hyman2020}. Flow through fractured systems depends on individual fracture properties, including aperture, orientation, and size, as well as the connectivity and spatial organization of the network~\citep{Witherspoon1980,hyman2019,Davy2024}. Fracture properties can also change over time as fluid-rock interactions cause mineral dissolution and precipitation, which alter fracture apertures and redistribute flow through the network~\citep{SingurindyBerkowitz2005,SteefelHu2022,ANDREWS2021124,Hyman2024}. Characterizing fluid flow and reactive transport in fractured media is essential for numerous subsurface applications such as groundwater management and contaminant remediation~\citep{Berkowitz2002,Lipson2005,Chapman2013}, geothermal energy production~\citep{Horne1983,LeiTsang2025}, geological carbon sequestration~\citep{Rutqvist2012,SteefelHu2022}, nuclear waste isolation~\citep{Selroos2012,SteefelLichtner1998}, geological hydrogen~\citep{purswani2026integrated} and traditional hydrocarbon extraction~\citep{karra2015effect,civan2015}.

Numerical models of fractured media attempt to account for complex fracture geometries and hydraulic properties while remaining computationally efficient across multiple spatial scales~\citep{Neuman2005,Berre2019,Viswanathan2022}. 
A range of approaches have been developed to represent flow and transport in these systems, such as equivalent continuum porous medium (ECPM), dual-continuum, discrete fracture network (DFN), and discrete fracture-matrix (DFM) models~\citep{Berre2019,Vaezi2025,Lei2025}. ECPM models replace individual fractures with effective hydraulic properties that describe the fractured medium as a whole~\citep{Long1982,Neuman2005}. 
Although computationally efficient, these approaches remove explicit fracture-network geometry that can alter the connectivity of preferential flow pathways~\citep{Neuman2005,Pachalieva2023}. Dual-porosity models represent fractures and the surrounding rock matrix as separate interacting continua~\citep{WarrenRoot1963,Kazemi1969,PruessNarasimhan1985}. 
These formulations rely on simplified descriptions of fracture-matrix mass exchange and averaged hydraulic properties, potentially limiting their ability to capture localized flow pathways and the effects of individual fracture connections~\citep{Neuman2005,Berre2019}. 
In contrast, DFN models explicitly represent individual fractures and their intersections, preserving the geometry, orientation, size, and spatial connectivity of the fracture network~\citep{Lei2025}. 
These models are particularly useful for investigating preferential flow and transport through connected fractures in low-permeability formations~\citep{painter2002power,Hyman2017}. 
DFM models extend explicit fracture representations by incorporating the surrounding porous matrix, allowing flow and transport to be resolved within both domains~\citep{KarimiFard2004,Flemisch2018,Hyman2022}. Explicitly resolving fracture-matrix interactions increases the complexity of mesh generation and numerical coupling, particularly in three-dimensional systems~\citep{Flemisch2018,Hyman2022}. 
Alternatively, upscaled discrete fracture-matrix (UDFM) models are an ECPM technique that upscales fracture and matrix properties into locally refined continuum meshes with the goal of improving the representation of fracture geometry and connectivity while maintaining compatibility with existing continuum-based solvers~\citep{Sweeney2020,Andrews2023}. 
Although UDFM reduces the need for explicit fracture-matrix discretization, its accuracy remains dependent on mesh resolution and the preservation of important fracture connections during upscaling and computational demands limit models to 2D or simple 3D domains~\citep{Pachalieva2023,ma2025efficient}.

Network representations of fractured media have long been used to explicitly represent fractures and to characterize their connectivity and influence on flow~\citep{Long1982,cacas1990a,cacas1990b}. 
Early DFN models, including the work of \citet{cacas1990a}, used fracture geometry and connectivity to simulate flow through stochastic networks calibrated against field observations. 
The corresponding transport model was subsequently used to investigate solute migration through the connected fracture system~\citep{cacas1990b}. 
An explicit graph-theoretic description was introduced by~\citet{huseby1997}, who represented individual fractures by graph vertices and fracture intersections by graph edges. 
Subsequent studies used concepts from network theory to characterize fracture network topology~\citep{andresen2013,hope2015,lavoine2020}, identify transport relevant subnetworks and shortest-path channels~\citep{Hyman2017,aldrich2017}, and develop reduced representations for flow and transport~\citep{Karra2018,hyman2019,Doolaeghe2020,suttonGRL}. 
In these conventional graph representations, fractures or fracture intersections are retained as graph vertices, while physical attributes are incorporated through the graph edge. 
A more general representation was introduced by \citet{Hyman2018}, which represented fractures and fracture intersections as two sets of graph vertices. 
The resulting bipartite graph preserves both of these physical features explicitly and provides a representation from which the more conventional fracture and intersection graphs can be obtained as projections.

Established flow and transport simulators, including \texttt{PFLOTRAN}, \texttt{TOUGH}, \texttt{CrunchFlow}, \texttt{STOMP}, and \texttt{FEHM}, have been developed to model coupled thermo-hydro-mechanical processes~\citep{hammondPFLOTRAN,pruess2004tough,Steefel2015,WhiteOostrom2006,Xu2006,Zyvoloski2007}. 
Although these simulators differ in the details of their numerical implementations, a common approach is to use conservation equations with computational cells or control volumes, where mass accumulation is evaluated within each volume and fluxes are calculated across the interfaces between neighboring volumes~\citep{eymard2000,Steefel2015,WhiteOostrom2006}. 
For example, \texttt{PFLOTRAN}, \texttt{TOUGH}, and \texttt{FEHM} all use an integrated finite-volume formulation based on the two-point flux approximation (TPFA), where fluid fluxes are calculated from neighboring cells and their transmissibilities.
Conventional TPFA discretizations require a $K$-orthogonal mesh, where the geometry of neighboring control volumes is aligned with the permeability-weighted interface normals to ensure consistent flux approximations~\citep{eymard2000,Aavatsmark2002}. 
Voronoi tessellations provide an unstructured mesh geometry that satisfies this orthogonality condition for isotropic permeability, although additional considerations are required for anisotropic media~\citep{eymard2000,Aavatsmark2002,Bondua2017}.

In finite-volume formulations, the domain can be represented as a network of control volumes connected through interfaces that define the exchange of fluid and mass~\citep{eymard2000}. 
Each control volume stores fluid and solute mass, while the connecting interfaces define the pathways and transmissibilities governing movement between neighboring volumes. 
A fracture network can be thought of having a similar structure where fractures provide connected regions for fluid storage and transport, while fracture intersections establish connections between individual fractures~\citep{cacas1990a,Hyman2018}. 
This relationship suggests that individual fractures could be treated as computational control volumes. Fracture intersections would then define the connections through which mass is transferred. 
Such a representation would preserve the original network connectivity while reducing the number of computational elements needed to represent the fracture system. 
However, fracture connectivity alone does not provide the geometry or transmissibility information required for TPFA calculations. 
Additional treatment of control-volume properties and interfracture connections is needed to construct a numerically consistent representation~\citep{eymard2000,KarimiFard2004,Karra2018}.

In this study, we present the Bipartite Graph to finite-volume (\textsc{BiGraFV}) algorithm, a method for converting DFNs into bipartite graphs for finite-volume simulation of flow and transport that is $\mathbf{K}$-orthongonal and readily adaptable for standard two-point flux finite-volume based codes. 
We use the bipartite representation presented by \citet{Hyman2018} as the starting point for developing a finite-volume-compatible fracture network model. 
In \textsc{BiGraFV}, individual fractures are represented as computational control volumes and fracture intersections define the connections through which fluid and solute mass are exchanged.
This conceptual model allows flow and solute mass balances, along with complex geochemical processes such as precipitation and dissolution, to be resolved at their natural location within the fracture plane. 
Thus, \textsc{BiGraFV} retains the explicit connectivity of the original fracture network and provides geometric coefficents requires for codes that use a two-point flux finite-volume discretization.
%  the geometric and hydraulic properties required for interfracture flux calculations. 
% We focus on adapting the fracture-network representation to the requirements of TPFA, allowing the resulting model to be used with existing numerical solvers. 
We rigorously prove that the presented mapping is a valid TPFA mesh where the solution is well-posed, locally conservation, and adheres to the maximum principle. 

We verify the accuracy of \textsc{BiGraFV} by comparing flow and reactive transport in fracture networks of increasing geometric and hydraulic complexity with high-fidelity counterparts using {\sc dfnWorks} and {\sc pflotran}~\citep{Hyman201510, hammondPFLOTRAN, pflotran}. 
Then, each corresponding network is simulated using the \textsc{BiGraFV} algorithm to evaluate how well the reduced-order representation reproduces the flow and transport behavior. 
A flow-bias correction is introduced to compensate for systematic hydraulic differences introduced during model reduction and then computational speedup relative to the fully resolved DFN simulations is quantified. 
We show that by reducing the number of control volumes and preserving network-scale hydraulic behavior, BiGraFV enables simulations that would be potentially prohibitively expensive on fully resolved DFN meshes, particularly for ensemble and network-scale flow and reactive transport.

\section{Background}\label{sec:methods}
We begin with a brief overview of the two-point flux approximation (TPFA) scheme, to motivate our technique. 

\subsection{Finite-Volume Discretization and Geometric Requirements}
\label{sec:tpfa_background}

The goal of the \textsc{BiGraFV} representation is to construct a cell-centered finite-volume discretization that is compatible with a two-point flux approximation (TPFA). 
Here, we summarize the core aspects of the finite-volume formulation that are used to constrain the geometric coefficients based on the graph formulation. 
A complete derivation of the TPFA formulation, its relationship to Delaunay-Voronoi meshes, and the general $\mathbf{K}$-orthogonality condition is provided in the Supplementary Information.

Starting with Darcy's law, the volume flux $\mathbf{q}$ (m$^3$/m$^2$/s) is related to a driving force by
\begin{equation}
\mathbf{q}
=
-\frac{\mathbf{K}}{\mu}(\nabla p\ -\rho \mathbf{g}),.
\label{eq:darcy}
\end{equation}
Here, $\mathbf{K}$ (m$^2$) is the permeability tensor, $\mu$ is the dynamic viscosity (Pa$\cdot$s), $\rho$ is the fluid density (kg m${^-3}$), and $\mathbf{g}$ is gravitational acceleration (m s$^{-2}$). For succinctness, the gravitational force term ($\rho \mathbf{g}$) is omitted from subsequent derivations and is only used for the exposition simulation in Section~\ref{Exposition}. The volumetric flow rate $Q$ (m$^3$/s) through a surface of area $A$ with outward unit normal $\mathbf{n}$ is $Q = \mathbf{q}\cdot\mathbf{n}\,A$.
For the isotropic formulation used in this work, $\mathbf{K}_i=k_i\mathbf{I}$.
For an incompressible fluid in the absence of sinks and sources, the continuity equation is
\begin{equation}\label{eqn:continuity}
\nabla \cdot \mathbf{q} = 0\,.
\end{equation}

\subsubsection{Two-Point Flux Approximations}

Next, we discretize the domain into a set of non-overlapping control volumes $\{\Omega_i\}_{i=1}^{N_c}$ (m$^3$), with pressure unknown $p_i$ (Pa) associated with the point $\mathbf{x}_i \in \Omega_i$.
Neighboring cells $\Omega_i$ and $\Omega_j$, with pressure points $\mathbf{x}_i$ and $\mathbf{x}_j$ respectively, share a face $\sigma_{ij}$ of area $A_{ij}$ (m$^2$).

For steady incompressible flow, integrating the continuity equation \eqref{eqn:continuity} over a control volume $\Omega_i$ and applying the divergence theorem gives the local finite-volume balance
\begin{equation}
\sum_{\sigma_{ij}\subset\partial\Omega_i}
Q_{i,\sigma_{ij}}
=
-S_i,
\label{eq:fv_balance}
\end{equation}
\noindent where the discrete face flow rate
\begin{equation}
Q_{i,\sigma_{ij}}
=
-\int_{\sigma_{ij}} \mathbf{q}\cdot\mathbf{n}_{ij}\,dA
\label{eq:Qdef}
\end{equation}
(m$^3$/s) is defined as positive into cell $i$, with $\mathbf{n}_{ij}$ the outward unit normal to $\Omega_i$ on $\sigma_{ij}$, and $S_i$ is the integrated source or sink.
For an interior face, $Q_{j,\sigma_{ij}}=-Q_{i,\sigma_{ij}}$, so conservation is enforced locally between neighboring control volumes~\citep{eymard2000,moukalled2016}.

For two neighboring cells, let $d_{i,\sigma_{ij}}$ and $d_{j,\sigma_{ij}}$ denote the distances from their respective pressure points to the common face along the connection direction.
Approximating $\mathbf{q}$ as uniform over $\sigma_{ij}$, Eq.~\eqref{eq:Qdef} reduces to $Q_{i,\sigma_{ij}} \approx -\mathbf{q}_{ij}\cdot\mathbf{n}_{ij}\,A_{ij}$, and continuity of the resulting normal flux component, $q_{ij} = Q_{i,\sigma_{ij}}/A_{ij}$ (m$^3$/m$^2$/s), across the two half-connections requires a distance-weighted harmonic mean permeability at the interface.
Defining
\begin{equation}
K_{\sigma_{ij}}
=
\frac{
d_{i,\sigma_{ij}}+d_{j,\sigma_{ij}}
}{
\dfrac{d_{i,\sigma_{ij}}}{k_i}
+
\dfrac{d_{j,\sigma_{ij}}}{k_j}
},
\label{eq:harmonic_eq}
\end{equation}
and $d_{ij}=d_{i,\sigma_{ij}}+d_{j,\sigma_{ij}}$, the face transmissibility (m$^3\cdot$Pa$^{-1}\cdot$s$^{-1}$) is
\begin{equation}
T_{\sigma_{ij}}
=
\frac{A_{ij}K_{\sigma_{ij}}}
{\mu d_{ij}}.
\label{eq:face_transmissibility}
\end{equation}
The corresponding two-point volumetric flow rate (m$^3$/s) at the face is given by
\begin{equation}
Q_{i,\sigma_{ij}}
=
T_{\sigma_{ij}}
\left(p_j-p_i\right),
\label{eq:tpfa_flux}
\end{equation}
so that substitution into Eq.~\eqref{eq:fv_balance} gives the cell-centered discrete system
\begin{equation}
\sum_{j\in\mathcal{N}(i)}
T_{\sigma_{ij}}(p_j-p_i)
=
-S_i,
\label{eq:tpfa_balance}
\end{equation}
where $S_i$ is the integrated volumetric source/sink term (m$^3$/s).

Prescribed-pressure boundaries are treated analogously using a one-sided connection between the cell pressure point and the boundary face.
Thus, once the cell locations, connection areas, and half-connection distances are specified, the flow problem is completely defined by the transmissibilities and neighboring pressure unknowns.

\subsubsection{Geometric Requirement of the TPFA}

The two-point approximation imposes an additional geometric restriction regarding the vectors between the pressure points and the permeability tensor projected onto the face between them.
For neighboring pressure points, define
\begin{equation}
\mathbf{d}_{ij}
=
\mathbf{x}_j-\mathbf{x}_i,
\qquad
d_{ij}
=
\left\|\mathbf{d}_{ij}\right\|,
\qquad
\mathbf{e}_{ij}
=
\frac{\mathbf{d}_{ij}}{d_{ij}}.
\label{eq:connection_geometry}
\end{equation}
Then the two-point pressure difference approximates the directional pressure gradient along $\mathbf{e}_{ij}$ as 
\begin{equation}
\frac{p_j-p_i}{d_{ij}}
\approx
\nabla p\cdot\mathbf{e}_{ij}.
\label{eq:center_gradient}
\end{equation}
For isotropic permeability, however, the volumetric flux crossing $\sigma_{ij}$ depends on the pressure derivative in the face-normal direction. 
These two directions coincide when
\begin{equation}
\mathbf{e}_{ij}
\parallel
\mathbf{n}_{ij}.
\label{eq:orthogonal_condition}
\end{equation}
This orthogonality requirement results from the use of a two-point approximation for the face flux rather than the finite-volume conservation itself~\citep{eymard2000,moukalled2016}. 
If the cell-center connection and face normal are not aligned, a component of the pressure gradient contributing to the face flux cannot be represented by the two neighboring pressure unknowns alone.

A standard unstructured construction satisfying Eq.~\eqref{eq:orthogonal_condition} for isotropic permeability is the dual Delaunay--Voronoi mesh~\citep{palagi1994,fortune2017}. 
Delaunay edges define connections between neighboring pressure points, while the corresponding Voronoi faces lie on the perpendicular bisectors of those edges. 
The center-to-center connection is therefore normal to the finite-volume face. 
The complete geometric construction and its relationship to the TPFA are given in the Supplementary Information.

\subsubsection{$\mathbf{K}$-Orthogonality}

For anisotropic permeability, ordinary geometric orthogonality is not the general consistency condition because the tensor $\mathbf{K}$ may rotate the direction contributing to the normal Darcy flux. Using the symmetry of $\mathbf{K}$,
\begin{equation}
(\mathbf{K}\nabla p)\cdot\mathbf{n}_{ij}
=
\nabla p\cdot(\mathbf{K}\mathbf{n}_{ij}),
\end{equation}
so the relevant direction is the permeability-weighted face normal $\mathbf{K}\mathbf{n}_{ij}$. A two-point flux can therefore be retained when the point-to-point connection is aligned with this direction. For piecewise constant permeability on either side of a face, let $\bar{\mathbf{x}}_{ij}$ be a point on $\sigma_{ij}$. The local $\mathbf{K}$-orthogonality condition is~\citep{aavatsmark1998,Aavatsmark2002}
\begin{equation}
\bar{\mathbf{x}}_{ij}-\mathbf{x}_i
\parallel
\mathbf{K}_i\mathbf{n}_{ij},
\qquad
\bar{\mathbf{x}}_{ij}-\mathbf{x}_j
\parallel
\mathbf{K}_j\mathbf{n}_{ji}.
\label{eq:k_orthogonal_condition}
\end{equation}
When this condition is satisfied, the permeability contribution normal to the face can be represented by a scalar coefficient along each half-connection and combined using the same harmonic-permeability structure as Eq.~\eqref{eq:harmonic_eq}. 
The detailed derivation is given in the Supplementary Information.

% The present \textsc{BiGraFV} implementation assumes isotropic fracture
% permeability, $\mathbf{K}_i=K_i\mathbf{I}.$ 
% Consequently, $\mathbf{K}_i\mathbf{n}_{ij}=K_i\mathbf{n}_{ij}$ and Eq.~\eqref{eq:k_orthogonal_condition} reduces directly to the ordinary geometric condition in Eq.~\eqref{eq:orthogonal_condition}. 
% Thus, TPFA compatibility can be imposed by locating the computational face point on the line joining neighboring fracture pressure points and taking the associated face normal to be parallel to that connection. 
% This geometric requirement motivates the projection procedure introduced in Section~\ref{sec:bigrafv_connection_geometry}.

\subsection{Graph Representations of Fracture Networks}

As discussed in the introduction, there are a variety of graph representations of fracture networks all with different intentions, benefits, and drawbacks. 
In this study, we consider the bipartite graph representation developed by \citet{Hyman2018}. 

Consider a finite, simple, undirected graph that may be written as
\begin{equation}
G=(W,E),
\end{equation}
where $W$ is a finite set of vertices and $E$ is a set of unordered pairs of distinct vertices,
\begin{equation}
E
\subseteq
\binom{W}{2}
=
\left\{
\{w_a,w_b\} :
w_a,w_b\in W,\;
w_a\neq w_b
\right\}.
\label{eq:graph_edge_definition}
\end{equation}
Each edge $e \in E$ is a two-element subset of $\{w_a,w_b\}$ of $W$. Two vertices are adjacent when their unordered pair belongs to $E$~\citep{diestel2017,newman2018}.

A graph is bipartite if its vertex set can be partitioned into two disjoint sets $U$ and $V$
\begin{equation}
W
=
U\mathbin{\dot\cup}V,
\qquad
U\cap V=\emptyset,
\end{equation}
such that every edge has one endpoint in each partition. Thus, every vertex belongs to exactly one of the two sets, and the two sets together contain all vertices in the graph. A bipartite graph is then written as
\begin{equation}
G=(U,V,E),
\end{equation}
with
\begin{equation}
E
\subseteq
\left\{
\{u,v\} :
u\in U,\;
v\in V
\right\}.
\end{equation}
Every edge connects a vertex in $U$ to a vertex in $V$ and edges cannot connect two vertices within $U$ or two vertices within $V$. Consequently, vertices belonging to the same partition are never adjacent. This partition structure distinguishes a bipartite graph from a general graph and is particularly well suited to systems defined by an incidence relation between two distinct classes of objects~\citep{diestel2017,newman2018}.

\citet{Hyman2018} presented a method for representing a fracture network as a bipartite graph using the following mapping.  
Consider a fracture network $F=\{f_i\}_{i=1}^{N_f}$ containing $N_f$ fractures. 
Let $I$ denote the set of intersecting fracture pairs such that $(f_i,f_j)\in I$ when $f_i\cap f_j\neq\emptyset$. 
The number of intersections in the network is $N_I=|I|$.
A mapping $\Phi$ is defined from the fracture network, represented by $(F,I)$ to the bipartite graph $G=(U,V,E)$.
Vertices in $U$ correspond to fractures in $F$,
\begin{equation}\label{eq:dfn_to_graph_1}
\Phi:
f_i
\longmapsto
u_i\in U,
\end{equation}
while vertices in $V$ correspond to physical intersections between fractures,
\begin{equation}\label{eq:dfn_to_graph_2}
\Phi:
f_i\cap f_j
\longmapsto
v _{ij} \in V.
\end{equation}
The pre-image, $\Phi^{-1}$, of $u\in U$ is a single fracture and the pre-image of $v\in V$ is the pair of fractures associated with that intersection.

An edge connects $u\in U$ and $v\in V$ when the fracture represented by $u$ is one of the fractures defining the intersection represented by $v$,
\begin{equation}\label{eq:dfn_to_graph_3}
\{u,v\}\in E
\quad\text{if}\quad
\Phi^{-1}(u)\in\Phi^{-1}(v).
\end{equation}
The bipartite graph therefore retains fractures $U$ and fracture intersections $V$ as separate vertex classes, while the edge set $E$ records their incidence.

\section{Bipartite Graph to Finite-Volume Abstraction: The \textsc{BiGraFV} Algorithm}
\label{sec:graph_abstraction}
The \textsc{BiGraFV} algorithm combines TFPA and bipartite graph descriptions to construct a reduced finite-volume representation of a fracture network.
Let $G=(U,V,E)$ be the bipartite graph representation defined in Eq.~\eqref{eq:dfn_to_graph_1}--\eqref{eq:dfn_to_graph_3}.
Using the notation developed in Sec.~\ref{sec:tpfa_background} for control volumes $\Omega_i$ and their faces $\sigma_{ij}$, a mapping between these sets is defined as
\begin{equation}\label{eq:graph_to_CV_mapping}
    \phi : G(U) \rightarrow \{\Omega\}
\end{equation}
Each fracture vertex $u_i \in G(U)$ is represented by a finite-volume control volume $\Omega_i = \phi(u_i)$ containing a single pressure degree of freedom. 
For fracture control volume $\Omega_i$, the pressure point is located at $\vx_i=(x_i,y_i,z_i)$, and the control-volume size is obtained from the corresponding fracture volume. 

Each fracture-intersection vertex $v \in G(V)$ connecting fractures $i$ and $j$ defines a hydraulic connection $\sigma_{ij} = \phi(v)$ between the corresponding fracture control volumes control volumes $\Omega_i$ and $\Omega_{j}$, 
\begin{equation}
    \phi : G(V) \rightarrow \{\sigma\}\,.
\end{equation}
The physical intersection is represented by the graph node located at $\vg_{ij}=(x_c,y_c,z_c)$ and has physical intersection width $w_{ij}$. 

% Figure 1
\begin{figure}[pos=H]
\centering
\includegraphics[width=1\columnwidth,keepaspectratio]{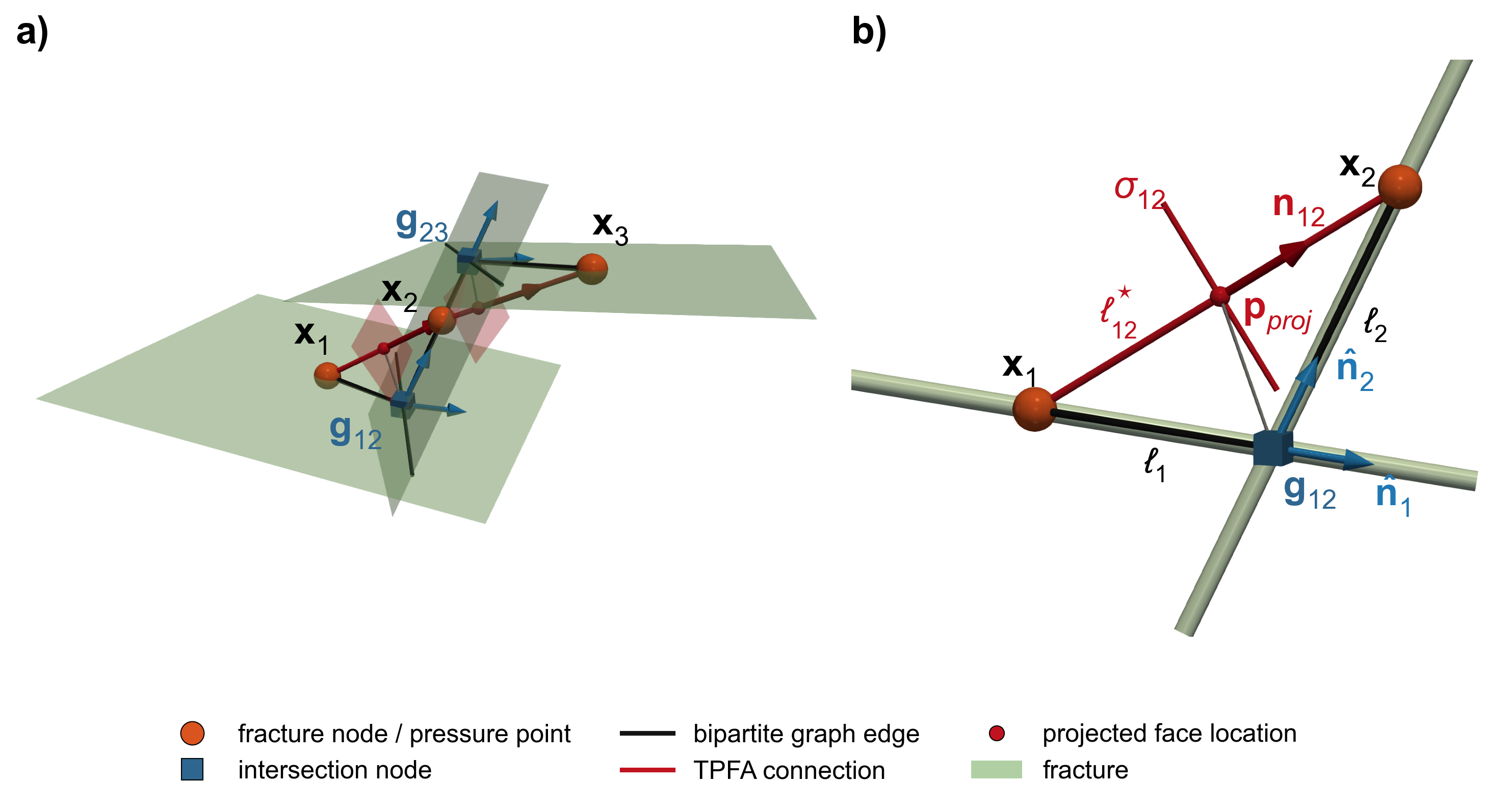}
\caption{Construction of the \textsc{BiGraFV} finite-volume representation shown as a simple network. a) Bipartite graph of the network. Each fracture has a fracture node at its pressure point $\vx_i$ (orange circles) and each fracture intersection has a node at the physical intersection location $\vg_{ij}$ (blue squares and the unit normals of the two intersecting fracture planes). Black lines represent edges where fractures meet at each intersection, for example the graph connects fractures 1 and 2 along the path $\vx_1\rightarrow\vg_{12}\rightarrow\vx_2$. The red lines are the TPFA connections that \textsc{BiGraFV} constructs between neighboring pressure points. b) Detailed diagram of the connection $\sigma_{12}$ between fractures 1 and 2. The intersection node $\vg_{12}$ does not lie on the normal joining the two pressure points, so the computational face location $\vp_{proj}$ is projected onto that line (grey line). The face normal $\vn_{12}$ is taken along the connection of length $\ell^\star_{12}$ with the face $\sigma_{12}$.}\label{fig1}
\end{figure}

\subsection{Construction of a TPFA-Compatible Connection Geometry}
\label{sec:bigrafv_connection_geometry}
The present \textsc{BiGraFV} implementation assumes isotropic fracture permeability, $\mathbf{K}_i=k_i\mathbf{I}$.
Consequently, $\mathbf{K}_i\mathbf{n}_{ij}=K_i\mathbf{n}_{ij}$ and Eq.~\eqref{eq:k_orthogonal_condition} reduces directly to the ordinary geometric condition in Eq.~\eqref{eq:orthogonal_condition}.
Thus, TPFA compatibility can be imposed by locating the computational face point on the line joining neighboring fracture pressure points and taking the associated face normal to be parallel to that connection.
However, the physical fracture-intersection location $\vg_{ij}$ does not necessarily lie on the plane normal $\mathbf{n}$ joining the two connecting fracture pressure points, i.e., the naive mapping is not $\mathbf{K}$-orthogonal, and the geometry inherited directly from the bipartite graph may not be compatible with the geometric requirements of the TPFA.

To address this inconsistency, the \textsc{BiGraFV} algorithm performs two operations on $\sigma_{ij} = \phi(v)$: first, a computational face location is projected onto the plane normal $\mathbf{n}$ line connecting the neighboring pressure points so that the resulting connection is compatible with the TPFA geometry; second, the hydraulic area associated with the original graph connection is adjusted for the change in total connection length so that the effective local connection conductance is retained from the original fracture geometry. Figure~\ref{fig1} illustrates the original fracture network geometry and shows the projection and the connection following the operation. 

\subsubsection{Projection of Intersection Nodes}

Consider two fracture control volumes $i$ and $j$ connected through a physical fracture intersection located at $\vg_{ij}$. 
Define the vector joining their pressure points as
\begin{equation}
    \mathbf{d}_{ij} = \vx_{j} - \vx_i.
    \label{eq:bigrafv_connection_vector}
\end{equation}
The physical intersection is first orthogonally projected onto the line containing $\vx_i$ and $\vx_{j}$. The position of the projection along this line is determined by
\begin{equation}
    s_0 = \frac{(\vg_{ij} - \vx_i) \cdot (\vx_{j} - \vx_i)}{(\vx_{j} - \vx_i) \cdot (\vx_{j} - \vx_i)},
    \label{eq:faceproj}
\end{equation}
which gives the unrestricted projected face location
\begin{equation}
    \vp_{proj} = \vx_i + s_0(\vx_{j} - \vx_i).
    \label{eq:faceproj_unrestricted}
\end{equation}
$\vp_{proj}$ is the \textsc{BiGraFV} equivalent of $\bar{\mathbf{x}}_{ij}$ in Eq.~\ref{eq:k_orthogonal_condition}. The resulting computational face is orthogonal to the cell-center connection. 

% In the present implementation, fracture permeability within each graph cell is isotropic, such that $\mathbf{K}_i = K_i\mathbf{I}$, and ordinary geometric orthogonality is equivalent to the $\mathbf{K}$-orthogonality condition developed previously. For future anisotropic formulations, the required connection geometry would instead depend on the direction of the permeability-weighted face normal $\mathbf{K}\mathbf{n}$.

For $0 < s < 1$, the orthogonal projection lies between the two cell centers and $\vp_{proj}$ provides the finite-volume face location. 
Values of $s$ at or near the endpoints, or values that place the projection outside the cell-center segment, are treated separately.

First, if the physical intersection $\vg_{ij}$ is both approximately collinear with the pressure-point connection and coincident with either pressure point within the prescribed geometric tolerance, the intersection does not define a usable finite-volume face location. 
The computational face is placed at the midpoint
\begin{equation}
    \vp_{proj} = \frac{1}{2} \left( \vx_i + \vx_{j} \right).
    \label{eq:midpoint_face}
\end{equation}
Otherwise, the projected face is constrained to remain within the open portion of the pressure-point connection. Defining $\varepsilon_s$ as the minimum fractional distance from either endpoint, the projection parameter used by \textsc{BiGraFV} is
\begin{equation}
    s =
    \begin{cases}
        \varepsilon_t,     & s_0 \leq \varepsilon_t, \\
        1 - \varepsilon_t, & s_0 \geq 1 - \varepsilon_t, \\
        s_0,               & \text{otherwise},
    \end{cases}
    \label{eq:clamped_projection_parameter}
\end{equation}
and the corresponding face location is
\begin{equation}
    \vp_{proj} = \vx_i + s(\vx_{j} - \vx_i).
    \label{eq:faceprojloc}
\end{equation}
The present implementation uses $\varepsilon_s = 0.05$, so that a computational face remains at least $5\%$ of the cell-center connection length from either pressure point. The midpoint and endpoint constraints are numerical regularizations of the projected geometry so that the resulting computational face lies on the connection between $\vx_i$ and $\vx_{j}$.

\subsubsection{Effective Hydraulic Area}
\label{sec:effective_connection_area}

The distances from the two fracture pressure points to the physical fracture intersection are
\begin{equation}
    \ell_i = \left\| \vx_i - \vg_{ij} \right\|, \qquad
    \ell_{j} = \left\| \vg_{ij} - \vx_{j} \right\|.
    \label{eq:original_path_lengths}
\end{equation}

For the parallel-plate representation used here, the permeability of fracture $i$ is related to its hydraulic aperture $b_i$ by $k_i = b_i^2/12$, with an analogous expression for fracture $j$. Because the connection area contributes an additional factor of aperture, the hydraulic resistance of each fracture-side segment depends on $b^3$.

The original two-segment connection is represented in the TFPA framework using the fracture permeabilities $k_i$ and $k_{j}$ together with a common connection area. An effective connection aperture $b_{A,ij}$ can be defined such that the corresponding finite-volume connection reproduces the hydraulic resistance of the original two fracture-side segments. This gives
\begin{equation}
    b_{A,ij} = \frac{\dfrac{\ell_i}{b_i^2} + \dfrac{\ell_{j}}{b_{j}^2}}{\dfrac{\ell_i}{b_i^3} + \dfrac{\ell_{j}}{b_{j}^3}}.
    \label{eq:effective_connection_aperture}
\end{equation}
The effective hydraulic area associated with the original graph connection is then
\begin{equation}
    A_{ij} = b_{A,ij} w_{ij}.
    \label{eq:original_connection_area}
\end{equation}

Equation~\eqref{eq:effective_connection_aperture} accounts for both unequal fracture apertures and unequal distances between the fracture pressure points and the physical intersection, providing heterogeneous hydraulic properties and retaining the original half-connection lengths.

% \subsection{Scaling of the Transformed Finite-Volume Connection}
% \label{sec:face_area_scaling}

The effective area $A_{ij}$ defined above represents the hydraulic behavior of the original graph connection
\[
    \vx_i \rightarrow \vg_{ij} \rightarrow \vx_{j},
\]
whose total path length is
\begin{equation}
    \ell_{ij} = \ell_i + \ell_{j}.
    \label{eq:original_total_connection_length}
\end{equation}

The TPFA-compatible representation instead uses the $\mathbf{n}$ normal connection between the two fracture pressure points.
For a collinear configuration in which the physical intersection lies between the two pressure points,
\begin{equation}
    \ell_{ij}^\star = \ell_i + \ell_{j},
\end{equation}
no geometric correction is required. $\ell_{ij}^\star$ is the \textsc{BiGraFV} equivalent pressure point center to pressure point center distance as in Eq.~\ref{eq:connection_geometry}. For a non-collinear graph connection, however,
\begin{equation}
    \ell_{ij}^\star < \ell_i + \ell_{j},
\end{equation}
by the triangle inequality. Using the effective area $A_{ij}$ without accounting for this reduction in path length would increase the conductance assigned to the transformed connection.

Because the heterogeneous hydraulic properties of the original graph connection have already been incorporated into $A_{ij}$, the subsequent transformation is treated as a purely geometric correction. Preservation of the effective conductance assigned to the lumped connection requires the ratio of effective area to total connection length to remain unchanged,
\begin{equation}
    \frac{\widehat{A}_{ij}}{\ell_{ij}^\star} = \frac{A_{ij}}{\ell_i + \ell_{j}}.
    \label{eq:connection_conductance_preservation}
\end{equation}

We therefore define
\begin{equation}
    \widehat{A}_{ij} = \gamma_{ij} A_{ij},
    \label{eq:effective_connection_area_scaled}
\end{equation}
where the geometric scaling factor is
\begin{equation}
    \gamma_{ij} = \frac{\ell_{ij}^\star}{\ell_i + \ell_{j}}.
    \label{eq:connection_geometry_scaling}
\end{equation}
Substitution of Eq.~\eqref{eq:original_connection_area} gives the connection area supplied to the transformed finite-volume representation,
\begin{equation}
    \widehat{A}_{ij} = \gamma_{ij} b_{A,ij} w_{ij}.
    \label{eq:scaled_connection_area}
\end{equation}
Thus, Eq.~\ref{eq:scaled_connection_area} can be rearranged into Eq.~\ref{eq:connection_conductance_preservation}, so the transformation from the original graph path to the straight TPFA-compatible connection does not alter the effective conductance assigned to the reduced connection.

In summary, the mapping $\phi$ assigns to $\sigma_{ij}=\phi(v)$ the following properties:
\begin{enumerate}
\item a face location $\vp_{proj}=\vx_i+t(\vx_{j}-\vx_i)$ with $t\in[\varepsilon_t,1-\varepsilon_t]\subset(0,1)$, Eq.~\eqref{eq:clamped_projection_parameter}--\eqref{eq:faceprojloc};
\item a face normal $\vn_{ij}=\vd_{ij}/\ell^\star_{ij}$, the unit vector along the pressure-point connection, Eq.~\eqref{eq:bigrafv_connection_vector};
\item a face area $\widehat{A}_{ij}=\gamma_{ij}b_{A,ij}w_{ij}$, Eq.~\eqref{eq:scaled_connection_area}.
\end{enumerate}

\subsection{Validity of BiGraFV as a two-point flux finite-volume mesh}

Next, we prove that the mapping of the bipartite graph $\phi: G=(U,V,E) \rightarrow (\Omega, \sigma_{i,j})$ Eq.~\eqref{eq:graph_to_CV_mapping}, is a valid mesh for the two-point flux approximation (TPFA). 

\begin{definition}[Valid TPFA Mesh]
\label{def:tpfv_mesh}
Following \citet{eymard2000}, a given collection of control volumes $\{\Omega_i, \vx_i\}_{i=1}^{N_c}$ with faces $\{\sigma_{ij}\}$, outward normals $\vn_{ij}$, and areas $A_{ij}$ is a \emph{valid TPFA mesh} under the following conditions:
\begin{enumerate}
\item \textbf{Partition.} The member of the set $\Omega_i$ are non-overlapping control volumes, each with a single assigned pressure point $\vx_i\in\Omega_i$ and volume.
\item \textbf{Face assignment.} Each interior face $\sigma_{ij}$ is shared by exactly two control volumes $\Omega_i,\Omega_j$; each boundary face is assigned to exactly one control volume.
\item \textbf{$\mathbf{K}$-orthogonality.} For each $\sigma_{ij}$, there exists a point $\bar\vx_{ij}\in\sigma_{ij}$ such that
\begin{equation}
\bar\vx_{ij}-\vx_i \parallel \mathbf{K}_i\vn_{ij},
\qquad
\bar\vx_{ij}-\vx_j \parallel \mathbf{K}_j\vn_{ji}.
\label{eq:korth_def}
\end{equation}
\item \textbf{Positivity.} The resulting face transmissibility $T_{ij}$ is finite and strictly positive.
\end{enumerate}
If these conditions are met, then the mesh is a valid a cell-centered TPFA discretization that is well-defined, mass-conservative, and yields an irreducible M-matrix satisfying the discrete maximum principle, cf.~\citet{eymard2000} for details.
\end{definition}

\begin{lemma}
\label{lemma:intersection}
Every node $v=\Phi(f_i\cap f_j)$ in the construction of the bipartite graph, corresponds to a single segment or point.
\end{lemma}
\begin{proof}
We start by assuming the general position that the construction of the DFN leads to a geometric configuration that avoids degenerate and non-generic coincidences. 
Since $f_i$ and $f_j$ are planar  objections, their intersection $f_i\cap f_j$ is therefore a single segment or a point. 
Note that no three fractures share an intersection of positive length, because if three fractures meet, their common intersection is a single point, rather than a segment.
\end{proof}

\begin{theorem}[\textsc{BiGraFV} yields a valid TPFA mesh]
\label{thm:main}
Let $\{\Omega_i,\sigma_{ij}\}=\phi(G)$ be constructed under \eqref{eq:graph_to_CV_mapping}. 
Then $\{\Omega_i,\sigma_{ij}\}$ is a valid TPFA mesh in the sense of Definition~\ref{def:tpfv_mesh}.
\end{theorem}

\begin{proof}
To show this, we need to confirm the four aspects of the definition provided in Definition~\ref{def:tpfv_mesh}.
\item \textbf{Partition.} By construction $\phi:G(U)\to\{\Omega\}$ is a bijection where each fracture node $u_i$ is assigned a single pressure point $\vx_i$ and volume $\Omega_i$ (Sec.~\ref{sec:graph_abstraction}). Recall that the volumes are non-overlapping by construction of the DFN. 

\item \textbf{Face assignment}. 
Starting from Lemma~\ref{lemma:intersection} we know that every node $v$ corresponds to a single segment or point.
Thus $v$ is adjacent to exactly the two vertices $u_i,u_j\in G(U)$ when interior, or to exactly one of $u_i,u_j$ when $v$ lies on a boundary face of the domain. 
Hence $\phi(v)=\sigma_{ij}$ is shared by exactly $\Omega_i$ and $\Omega_j$ (interior) or assigned to exactly one of $\Omega_i,\Omega_j$ (boundary).

\item \textbf{$\mathbf{K}$-orthogonality.} 
% Considering the projections presented in Sec.~\ref{sec:bigrafv_connection_geometry}. 
% They are designed to ensure $\mathbf{K}$-orthogonality, defined as $\bar\vx_{ij}\in\sigma_{ij}$ 
% \begin{equation}
% \bar\vx_{ij}-\vx_i \parallel \mathbf{K}_i\vn_{ij},
% \qquad
% \bar\vx_{ij}-\vx_j \parallel \mathbf{K}_j\vn_{ji}.
% \end{equation}
Starting with the projected point \eqref{eq:faceprojloc}, 
\[
    \vp_{proj} = \vx_i + s(\vx_j - \vx_i).
\] 
Note that the difference $\vp_{proj}-\vx_i\parallel\vd_{ij}$ because 
\[
    \vp_{proj}-\vx_i = s \vd_{ij}.
\]
where 
\[
\vd_{ij} = \vx_{j} - \vx_i.
\]
Recall that by construction the face $\sigma_{ij}$ has a face normal $\vn_{ij}=\vd_{ij}/\ell^\star_{ij}$, being the unit vector along the pressure-point connection.
So, $\vd_{ij}\parallel\vn_{ij}$.

Since $\mathbf{K}_i=k_i\mathbf{I}$ implies that $\mathbf{K}_i\vn_{ij}=k_i\vn_{ij}\parallel\vn_{ij}$, it follows that 
\[
    \vp_{proj}-\vx_{i}\parallel\mathbf{K}_i\vn_{ij}.
\]
The same proofs holds for $\vp_{proj}-\vx_j$ and extends to all $\sigma_{ij}$.

\item \textbf{Positivity.} Adopting the definition of transmissibility
\[
T_{ij}=\frac{\widehat{A}_{ij}K_{\sigma_{ij}}}{\mu\,\ell^\star_{ij}}.
\]
we show that each part is finite and strictly positive. 
For the adjusted area 
\[ 
    \widehat{A}_{ij} = \gamma_{ij} b_{A,ij} w_{ij}
\]
The parameter $\gamma_{ij} \in (0,1]$ is a combination of lengths ($\ell > 0$), the apertures $b_{A,ij}$ and widths $w_{ij}$ are all physical positive quantities. 
The harmonic average $K_{\sigma_{ij}}$ is positive whenever $k_i,k_{j}>0$.
The dynamic viscosity $\mu$ is positive.
And the length $\ell^\star_{ij} > 0 $ since $\vx_i \neq \vx_j$. 

All four conditions hold, proving the claim.
\end{proof}

The standard consequences of Definition~\ref{def:tpfv_mesh} for a TPFA discretization are the following corollary.
\begin{corollary}[Well-posedness, conservation, and the maximum principle]
\label{cor:wellposed}
Let $\mathbf{D}^\top \mathbf{T} \mathbf{D}$ be the discrete TPFA operator assembled on $\{\Omega_i,\sigma_{ij}\}$ using the transmissibilities of Theorem~\ref{thm:main}. Then:
\begin{enumerate}
\item $\mathbf{D}^\top \mathbf{T} \mathbf{D}$ is symmetric positive semi-definite, and is an irreducible M-matrix on any connected component with at least one Dirichlet face;
\item the resulting discrete solution satisfies the discrete maximum principle;
\item for every $\sigma_{ij}$ and every choice of cell set $S$, $\mathbf{F}=\mathbf{T}\mathbf{D}\mathbf{p}$ conserves flux exactly: sources equal net boundary flux across $\partial S$.
\end{enumerate}
\end{corollary}
\begin{proof}
By Theorem~\ref{thm:main}, $\phi(G)$ satisfies Definition~\ref{def:tpfv_mesh}; the claims then follow as the standard consequences of Definition~\ref{def:tpfv_mesh} for a TPFA discretization, see~\citet{eymard2000}.
\end{proof}

\subsection{Global Hydraulic Bias Correction}
\label{sec:biasCorrection}
The preceding transformations preserve the connectivity of the original DFN and the effective hydraulic conductance assigned to individual reduced connections. 
However, preservation of local connection properties does not require the graph model to reproduce the domain-scale hydraulic response of the fully resolved DFN. 
In the \textsc{BiGraFV} representation, each fracture is represented by a single pressure degree of freedom. This dimensional reduction removes intra-fracture pressure variation and may introduce a residual difference in the volumetric flow predicted by the two models.

Consider a scenario where steady-flow is simulated using both highifidelity DFN and the graph models under the conditions. 
Let $Q_D$ denote the steady-state volumetric flow rate through the reference DFN and $Q_G$ the corresponding flow through the graph model.
The discrepancy between the two models is given by  
\begin{equation}
\alpha_0
=
\frac{Q_D}{Q_G},
\label{eq:analytical_permeability_bias_factor}
\end{equation}
with the entire derivation in Supplemental Information.
By uniformly applying this correction factor to the fracture-permeability field of the graph model,
\begin{equation}
k_i^\prime
=
\alpha_0 k_i\,.
\label{eq:analytical_corrected_graph_permeability}
\end{equation}
one applies a global bias correction to the system, and the out going volumetric flow rates will match. 

The correction is applied uniformly to all graph cells so that the relative spatial variability of the original hydraulic-property field is preserved. Only the overall magnitude of the permeability field is modified. We restrict the matching criterion to the boundary flow rate $Q_D$, since this is both the quantity of interest and the only constraint a single-parameter correction can satisfy exactly. Matching pressures node-by-node would require a correspondence between the DFN and graph discretizations and additional degrees of freedom in the correction, and is outside the scope of the present global bias correction. Additionally, the correction is only required when flow is driven by prescribed pressure boundary conditions. Because $\alpha_0$ multiplies every graph permeability by the same factor, it changes the pressure difference required to carry a given flow, but not the partitioning of that flow among the fractures. When the total flow is instead prescribed as a boundary condition, for example in injection or pumping, the corrected and uncorrected graphs produce identical flow fields and transport, so no correction is needed.

\section{Verification and Numerical Validation}
\label{sec:verification_results}

The \textsc{BiGraFV} formulation is evaluated using flow and reactive transport simulations in fracture networks that progressively increase in geometric, hydraulic, and transport complexity.
We compare \textsc{BiGraFV} simulations with high-fidelity counterparts using the same network geometry using the same flow and reactive transport simulator.
Within each pair, the fracture geometry, random seed, hydraulic properties, pressure boundary conditions, transport properties, and simulation duration are identical.
Although both methods are discrete fracture networks (DFN), we refer to the high-fidelity model as the DFN and \textsc{BiGraFV} as the graph.

\subsection{Simulation Setup}
\label{sec:simulations}

Fracture networks are generated using the open-source software package \textsc{dfnWorks}.
In the high-fidelity DFN, the fracture surfaces are meshed using unstructured triangular elements that conform at fracture intersections and external boundaries.
The meshing workflow uses the Feature Rejection Algorithm for Meshing (FRAM) and near-Maximal Poisson sampling (nMAPS) implemented through \textsc{LaGriT}~\citep{hyman2014conforming,krotz2022maximal,lagrit2011}.
The resulting mesh is converted to a \textsc{PFLOTRAN} unstructured grid to solve the flow and transport equations. 
The fully meshed DFN is treated as an independent high-resolution numerical reference against which the reduced representation is compared.
We refer readers to \citet{Hyman201510} for a more in-depth description of \textsc{dfnWorks}.

\subsubsection{Reference DFN Generation }
\label{sec:dfn_inputs}

A summary of each network and its properties is provided in Table \ref{tab:network_parameters}. 
With the exception of the deterministic three-fracture verification problem and the reactive-transport demonstration, comparisons are performed using 30 paired DFN and \textsc{BiGraFV} realizations.

\begin{table*}[htb!]
\centering
\caption{Summary of the fracture-network configurations used to evaluate
\textsc{BiGraFV}.}
\label{tab:network_parameters}
\scriptsize
\renewcommand{\arraystretch}{1.25}
\setlength{\tabcolsep}{4pt}
\begin{tabularx}{\textwidth}{
    @{}
    p{2.0cm}
    p{2.3cm}
    X
    X
    X
    X
    @{}
}
\toprule
\textbf{Network} &
\textbf{Domain and realizations} &
\textbf{Fracture geometry} &
\textbf{Orientation and intensity} &
\textbf{Hydraulic properties} &
\textbf{Model size and application} \\
\midrule

Three-fracture &
$1\times1\times1~\mathrm{m}$;
one deterministic network &
Three rectangular fractures with radius $r=0.5~\mathrm{m}$ arranged as a
single connected path &
Two fracture normals are aligned with the $z$ direction, and the connecting
fracture normal is aligned with the $x$ direction &
Uniform intrinsic permeability
$k=1.0\times10^{-12}~\mathrm{m}^{2}$;
$p_{\mathrm{in}}=2.0~\mathrm{MPa}$ and
$p_{\mathrm{out}}=1.0~\mathrm{MPa}$ &
Three fractures; used for comparison with a resistor-in-series solution and
for verification of indexing and flow conservation at intersections and
boundaries \\

\addlinespace

Constant size &
$25\times10\times10~\mathrm{m}$;
30 stochastic realizations &
Three families of square fractures with aspect ratio one and constant
characteristic size $4~\mathrm{m}$ &
Mean trend--plunge orientations
$(0^{\circ},0^{\circ})$, $(0^{\circ},90^{\circ})$, and
$(90^{\circ},0^{\circ})$;
Fisher $\kappa=20$;
$P_{32}=0.7~\mathrm{m}^{-1}$ per family &
Log-normally distributed aperture with mean
$b=1.0\times10^{-4}~\mathrm{m}$;
$\sigma_{\ln b}=0$, $0.3$, and $0.5$ (Sec. \ref{sec:constant_network});
$p_{\mathrm{in}}=2.0~\mathrm{MPa}$ and
$p_{\mathrm{out}}=1.0~\mathrm{MPa}$ &
$208\pm5$ fractures, ranging from 197 to 217;
used to evaluate the effects of hydraulic heterogeneity on steady-state flow
and conservative transport \\

\addlinespace

Truncated power-law &
$100\times50\times50~\mathrm{m}$;
30 stochastic realizations &
One family of elliptical fractures represented by eight-sided polygons;
$r$ follows a truncated power-law with
$\beta_r=1.8$, $r_{\min}=2~\mathrm{m}$, and $r_{\max}=15~\mathrm{m}$ &
Fisher $\kappa=1$ (Sec. \ref{sec:tpl_network});
$P_{32}=1.0~\mathrm{m}^{-1}$ &
Aperture correlated with fracture radius according to
$b=\frac{10^{-5}}{\sqrt{r}}$;
$p_{\mathrm{in}}=2.0~\mathrm{MPa}$ and
$p_{\mathrm{out}}=1.0~\mathrm{MPa}$&
$2146\pm70$ fractures, ranging from 2031 to 2286;
used to evaluate performance under increased geometric and topological
complexity \\

\addlinespace

Reactive transport &
$8\times4\times4~\mathrm{m}$;
one stochastic realization &
Three families of square fractures with aspect ratio one and constant
characteristic size $2~\mathrm{m}$ &
Mean trend--plunge orientations
$(0^{\circ},0^{\circ})$, $(0^{\circ},90^{\circ})$, and
$(90^{\circ},0^{\circ})$;
Fisher $\kappa=20$;
$P_{32}=0.7~\mathrm{m}^{-1}$ per family &
Uniform aperture
$b=1.0\times10^{-4}~\mathrm{m}$;
constant injection rate
$Q_{\mathrm{in}}=41.69~\mathrm{m^{3}\,yr^{-1}}$ and
$p_{\mathrm{out}}=1.0~\mathrm{MPa}$ &
13 fractures;
used for the reactive-transport demonstration \\

\bottomrule
\end{tabularx}
\end{table*}

%%%%%%%%%%%%%

\subsubsection{Steady-State Flow and Transport}
\label{sec:graph_flow}

Flow and reactive transport are performed in both the high-fidelity DFNs and the \textsc{BiGraFV} representation using \textsc{PFLOTRAN}~\cite{lichtner2015pflotran}, which uses a TPFA discretization.
Note that the geometric coefficients are general and the mesh is $\mathbf{K}$-orthogonal so any TPFA based code can be used.  
Flow is simulated according to~\eqref{eq:darcy} and~\eqref{eqn:continuity}.
In all simulations, unless otherwise noted, a pressure difference of $1~\mathrm{MPa}$ is imposed between the left and right domain boundaries using $p_{\mathrm{in}}=2.0~\mathrm{MPa}$ and $p_{\mathrm{out}}=1.0~\mathrm{MPa}$ Dirichlet boundary conditions.
Note that the governing equations for flow are linear in the pressure gradient, so the difference is arbitrary in terms of the flow field structure. 

Solute transport is simulated using a first order Eulerian finite-volume formulation. 
For a fully saturated, single-phase system, conservation of the $j$th chemical component is written as
\begin{equation}
\frac{\partial \left(\phi \Psi_j\right)}{\partial t}
+
\nabla \cdot
\left(
\mathbf{q}\Psi_j
-
\phi\mathbf{D}\nabla\Psi_j
\right)
=
Q_j
-
\sum_m \nu_{jm} I_m
-
\frac{\partial S_j}{\partial t},
\label{eq:reactive_transport}
\end{equation}
where $\Psi_j$ is the total aqueous concentration of component $j$, $\phi$ is porosity, $\mathbf{q}$ is the Darcy velocity, and $\mathbf{D}$ is the diffusion/dispersion tensor. The terms $Q_j$ and $S_j$ represent external sources and sorption, respectively, while $\nu_{jm}$ and $I_m$ are the stoichiometric coefficient and reaction rate of mineral $m$.

For a conservative tracer where the tracer does not participate in aqueous reactions, sorption, dissolution, or precipitation equation~\eqref{eq:reactive_transport} is reduced to the standard advection dispersion equation
\begin{equation}
\frac{\partial \left(\phi C\right)}{\partial t}
+
\nabla \cdot
\left(
\mathbf{q}C
-
\phi\mathbf{D}\nabla C
\right)
=0,
\label{eq:tracer_transport}
\end{equation}
where $C(\mathbf{x},t)$ is the tracer concentration. 

A pulse of conservative tracer is injected at the inflow boundary

\[
C(\mathbf{x},t)\big|_{\Gamma_{\mathrm{in}}}
=
\begin{cases}
C_0, & 0\leq t\leq T_{\mathrm{inj}},\\
0, & t>T_{\mathrm{inj}},
\end{cases}
\]
where \(C_0\) is the injected tracer concentration and \(T_{\mathrm{inj}}\) is the duration of injection. The tracer concentration is initially zero throughout the domain, \(C(\mathbf{x},0)=0\). 
Tracer breakthrough is evaluated from the tracer mass flux crossing the outflow boundary.
Under the zero-gradient transport condition at the outflow
boundary, the outlet tracer mass flux is 
\begin{equation}
\dot{M}_C(t)
=
\int_{\Gamma_{\mathrm{out}}}
C(\mathbf{x},t)
\mathbf{q}(\mathbf{x})\cdot\mathbf{n}\,
\mathrm{d}A.
\label{eq:btc_advective_flux}
\end{equation}
The overall timing of transported tracer mass is characterized using the
normalized first temporal moment,
\begin{equation}
\bar{t}
=
\frac{
\displaystyle\int_0^{t_{\mathrm{end}}}
t\,\dot{M}_C(t)\,\mathrm{d}t
}{
\displaystyle\int_0^{t_{\mathrm{end}}}
\dot{M}_C(t)\,\mathrm{d}t
},
\label{eq:first_temporal_moment}
\end{equation}
which represents the temporal center of mass of the BTC.

% We use the flow and transport model described in the next subsections to demonstrate the feasibility of using a FVM simulator with the \textsc{BiGraFV} algorithm. The results of flow and transport simulations performed using the BiGraFV algorithm are compared with fully meshed corresponding simulations using the Richards Flow and GIRT Transport schemes implemented in PFLTORAN for all four networks. Across the four networks we compare conservative tracer breakthrough curves, steady-state pressure fields, and mass flux to demonstrate the capabilities of BiGraFV to solve complex reactive transport models with reduced computational expense.

\subsubsection{Metrics}
For the evaluation, we compare the pressure values within each fracture in the two methods.
\textsc{BiGraFV} only produces one pressure per cell, so an average value is determined from the DFN simulation for comparison. 
Pressure agreement is quantified using $R^2$ and root mean square error (RMSE) across matched fracture-pressure pairs, together with the realization-level mean pressure bias. 
Bias is defined as $p_{\mathrm{G}}-p_{\mathrm{D}}$, or \textsc{BiGraFV} - meshed DFN, where $p_{\mathrm{D}}$ is the mean meshed DFN cell pressure within a fracture.
To determine whether the graph introduces a systematic pressure offset across an ensemble, a one-sample $t$-test is applied to the realization-level mean biases with the null hypothesis that the ensemble mean bias is zero. 
The realization, rather than the individual matched fracture pressure, is used as the statistical unit because each network realization is an independent model comparison, while pressure values within a realization are spatially correlated.

Transport agreement is evaluated using peak tracer flux, first-arrival and peak times, and the normalized first temporal moment of the breakthrough curve. 
Ensemble BTC agreement is further characterized using the overlap of the 2.5--97.5 percentile intervals. 
To quantify differences in BTC temporal shape, each realization-level BTC is normalized to unit temporal area and the
Kolmogorov--Smirnov (KS) distance is calculated between paired DFN and graph realizations. 
A conventional KS-test $p$-value is not used because the discrete points defining each BTC are time-dependent evaluations of a continuous mass flux rather than independent observations.

\subsection{Verification Examples}

\subsubsection{Three-Fracture Verification Network}
\label{sec:three_fracture_network}
The first test uses a deterministic three-fracture network in a $1\times1\times1~\mathrm{m}$ domain that form a single connected path between the inflow and outflow boundaries. 
Two fracture normal vectors are aligned with the $z$ direction and the connecting fracture normal is aligned with the $x$ direction. 
Each fracture is assigned a permeability of $k=1.0\times10^{-12}~\mathrm{m}^{2}$ and hydraulic aperture $b=3.464\times10^{-6}~\mathrm{m}$ upon adoption of the cubic law. 

\begin{figure}[pos=H]
\centering
\includegraphics[width=0.8\textwidth,keepaspectratio]{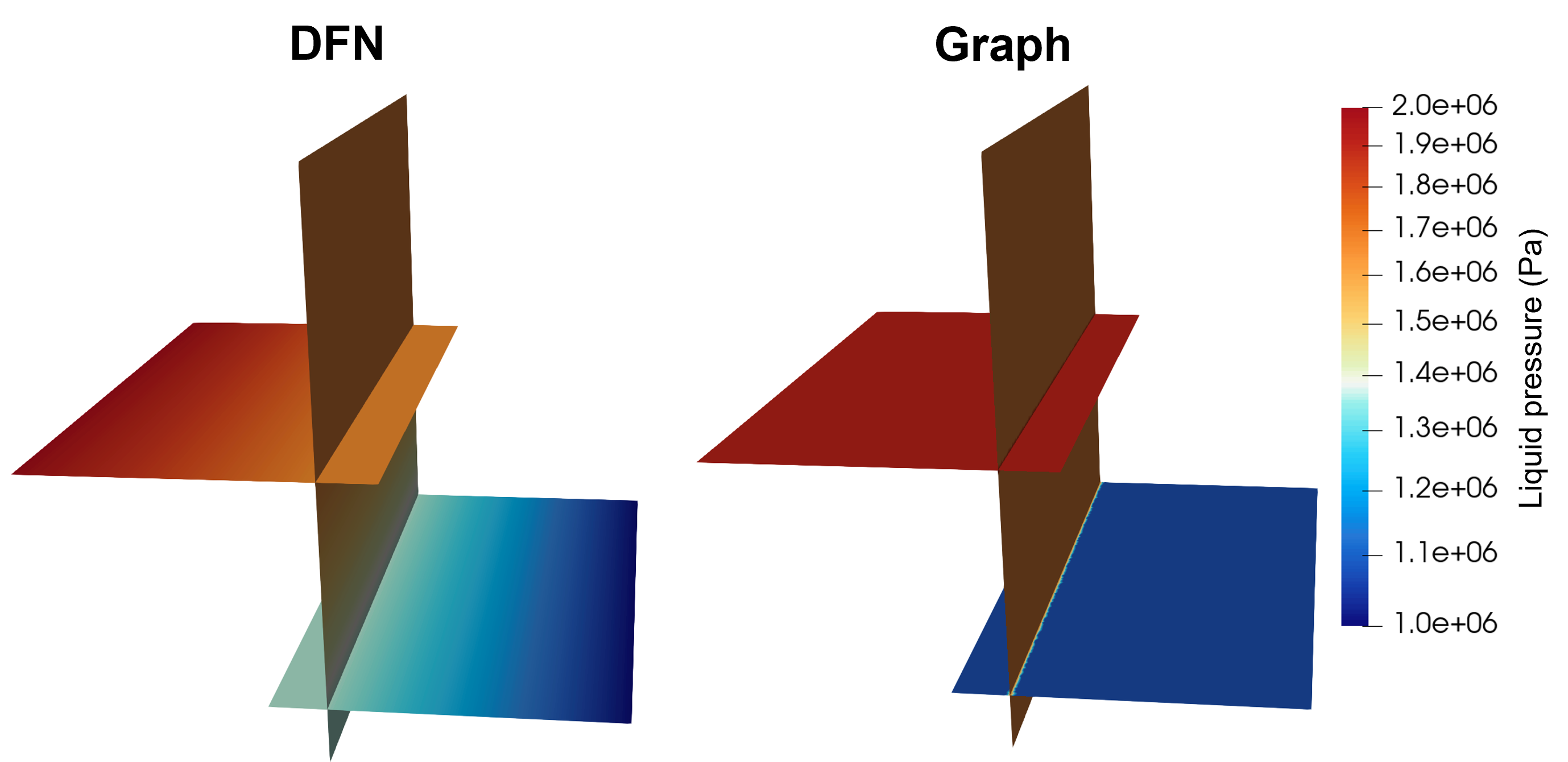}
\caption{Comparison of pressure solutions between a meshed DFN and the \textsc{BiGraFV} simulation using a three-fracture network. The DFN shows a pressure gradient from the inlet (left) to the outlet (right), while the graph simulation only has one pressure per fracture. This figure shows a qualitative verification that the \textsc{BiGraFV} algorithm matches flow from a meshed DFN model.}\label{fig3}
\end{figure}

Figure~\ref{fig3} compares the corresponding pressure solutions from the two methods. 
The DFN resolves a continuous pressure gradient over each fracture surface, while \textsc{BiGraFV} represents each fracture using a single pressure degree of freedom. 
The outgoing total volumetric flow rates are nearly identical and agree to $0.0014\%$. 

\subsubsection{Constant-Size Stochastic Networks}
\label{sec:constant_network}
The constant-size networks are designed to isolate the influence of hydraulic heterogeneity while minimizing variability associated with fracture size. 
Details of the network construction are in Table~\ref{tab:network_parameters}. 
Across the 30 realizations, the networks contain $207.9\pm5.1$ retained fractures, ranging from 197 to 217. 
The fully meshed DFNs contain approximately $2.79\times10^5$ control volumes.
The corresponding \textsc{BiGraFV} representations contain approximately 407 control volumes.

%\begin{figure}[htb!]
%\centering
%\includegraphics[width=0.5\textwidth,height=0.5\textheight,keepaspectratio]{Figure_4.png}
%\caption{a) Constant-size stochastic network in a $25\times10\times10~\mathrm{m}$ domain, with fractures colored by fracture family. b) Truncated power-law (TPL) network in a $100\times50\times50~\mathrm{m}$ domain, with fractures colored by fracture radius. 
%Arrows indicate the flow direction from inlet to outlet.}\label{fig4}
%\end{figure}

\begin{figure}[pos=H]
\centering
\includegraphics[width=0.5\textwidth,height=0.5\textheight,keepaspectratio]{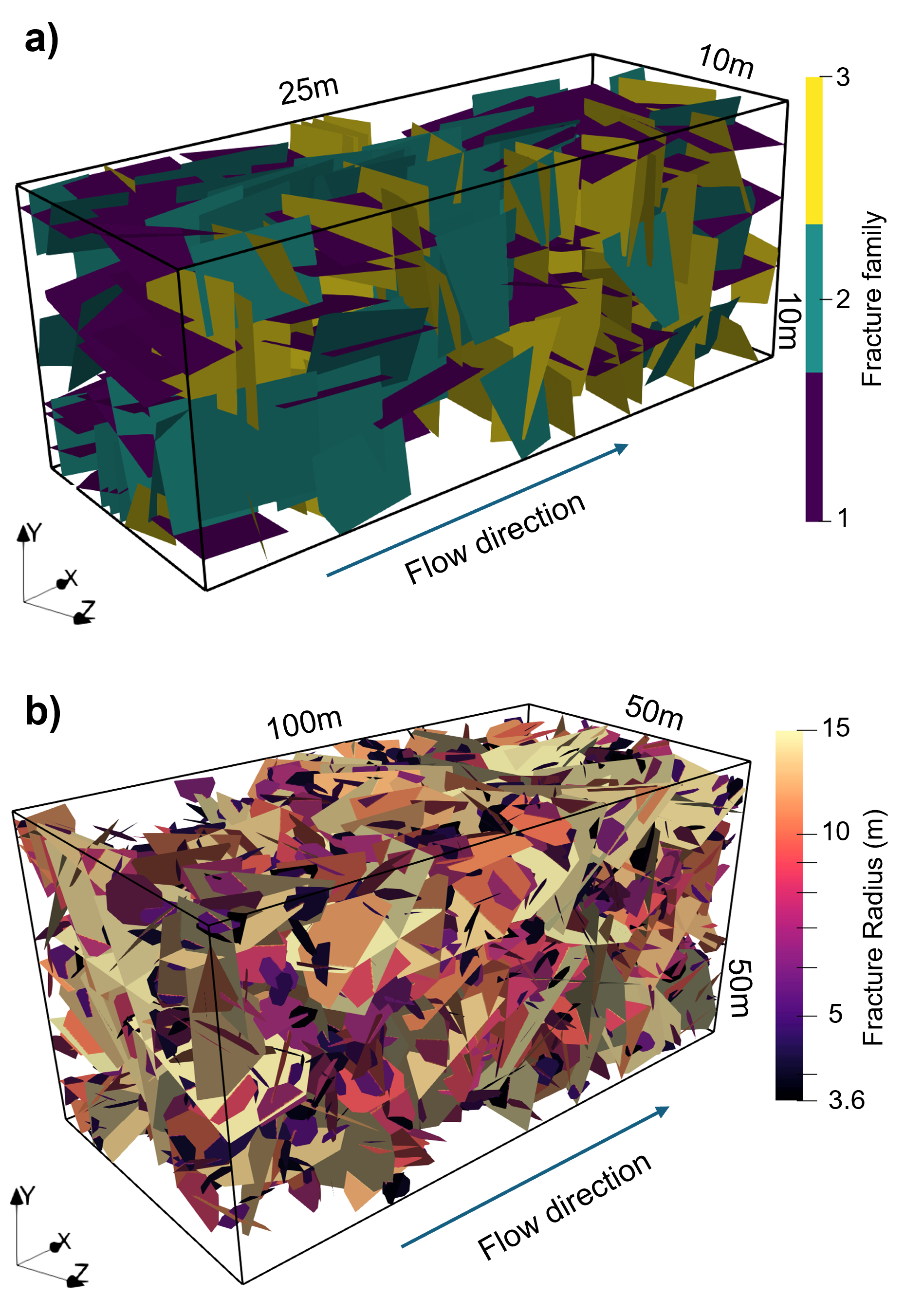}
\caption{a) Constant-size stochastic network in a $25\times10\times10~\mathrm{m}$ domain, with fractures colored by fracture family. b) Truncated power-law (TPL) network in a $100\times50\times50~\mathrm{m}$ domain, with fractures colored by fracture radius. 
Arrows indicate the flow direction from inlet to outlet.}\label{fig4}
\end{figure}

Hydraulic variability is included by sampling each fracture's hydraulic aperture from a log-normal distribution (Table~\ref{tab:network_parameters}) and log-standard deviations of $\sigma_{\ln b}=0$, 0.3, and 0.5, e.g., low to moderate hydraulic heterogeneity. 
The fracture geometries and generation parameters are fixed among the three ensembles so that differences in model behavior are due to hydraulic heterogeneity rather than changes in network structure~\citep{Kang2020Anomalous}.
% Although the $\sigma_b=0$ ensemble has uniform fracture apertures, its velocity field remains spatially heterogeneous because flow is redistributed through the irregular fracture network \cite{HYMAN2024104265}.  

%\begin{table*}[htbp]
%\centering
%\caption{Realized size and discretization statistics for the constant-size network ensemble. Values are mean $\pm$ standard deviation with the observed range in parentheses. The same geometries are used for all three aperture ensembles. \jeffrey{I don't think this table adds much to the discusion. Suggest dropping.}}
%\label{tab:constant_network_statistics}
%\scriptsize
%\renewcommand{\arraystretch}{1.2}
%\begin{tabular}{lcc}
%\toprule
%\textbf{Quantity} & \textbf{Mean $\pm$ SD} & \textbf{Range} \\
%\midrule
%Retained fracture cells & $207.87\pm5.10$ & 197--217 \\
%BiGraFV total cells & $406.73\pm16.33$ & 381--434 \\
%Added boundary cells & $198.87\pm12.03$ & 180--221 \\
%Internal connections / intersections & $336.70\pm15.83$ & 306--359 \\
%BiGraFV total connections & $535.57\pm21.52$ & 486--572 \\
%DFN mesh cells & $279202.60\pm10222.22$ & 258976--297142 \\
%\bottomrule
%\end{tabular}
%\end{table*}

\subsubsection{Pressure and Steady-State Flow}
\begin{figure}[pos=H]
\centering
\includegraphics[width=1\textwidth,height=0.4\textheight,keepaspectratio]{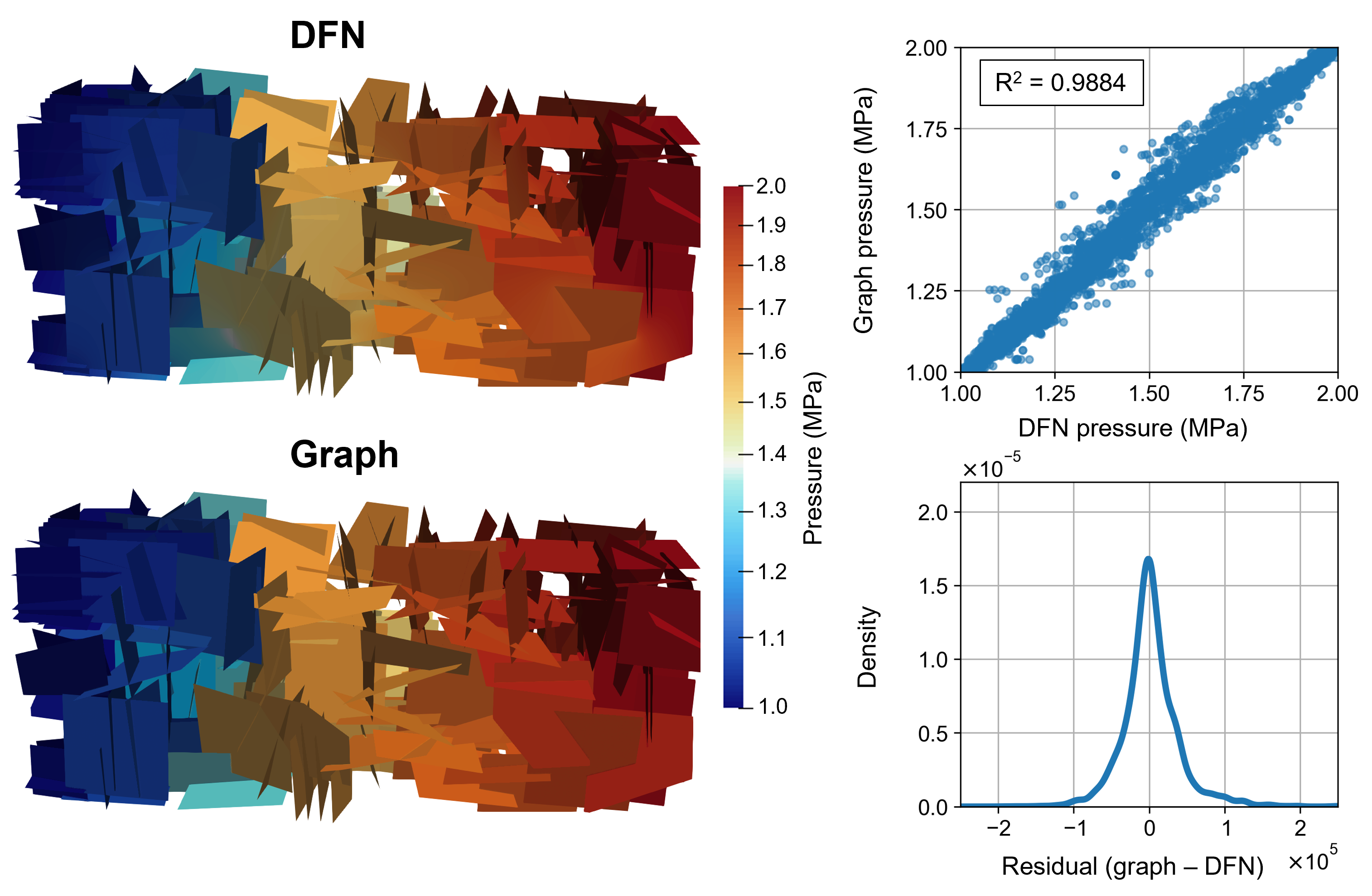}
\caption{Left) A representative network showing the pressure solutions for the meshed DFN and the \textsc{BiGraFV} graph. Top right) Paired per-fracture pressure values for the ensemble. DFN pressure value is taken as an average from all cells within an individual fracture. Bottom right) Kernel density estimate (KDE) of the residuals between the graph and DFN model predictions. Residuals centered near zero indicate agreement between the two models. This plot shows strong agreement in the pressure solutions between both models over the entire ensemble.}\label{fig5}
\end{figure}

\begin{figure}[pos=H]
\centering
\includegraphics[width=0.75\textwidth,height=0.5\textheight,keepaspectratio]{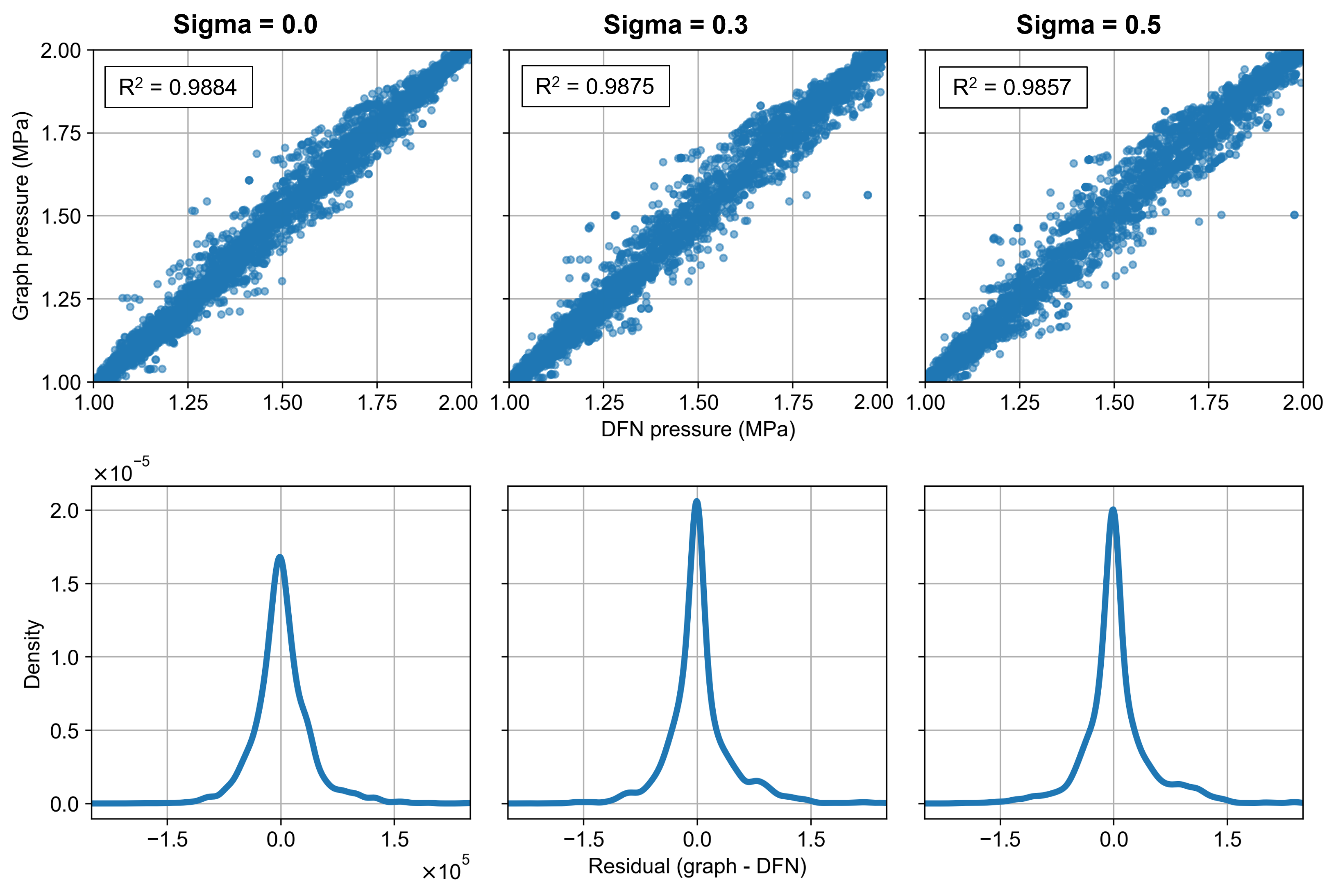}
\caption{Top row) Paired per-fracture pressure values for increasing aperture field variance ($\sigma_{\ln b} = 0$, $0.3$, and $0.5$) in the stochastic network. Bottom row) KDE of the residuals between the graph and DFN model predictions as aperture field heterogenity increases. This plot shows that the pressure solutions for both models show close agreement.}\label{fig6}
\end{figure}

Across all three aperture ensembles, \textsc{BiGraFV} reproduces the meshed-DFN fracture pressures closely (Table~\ref{tab:constant_pressure_statistics}; Figures~\ref{fig5} and \ref{fig6}). 
For the uniform apertures ensemble ($\sigma_{\ln b}=0$), the pooled comparison gives $R^2=0.988$ and an RMSE of $0.0375~\mathrm{MPa}$ (Table~\ref{tab:constant_pressure_statistics}). 
Increasing aperture heterogeneity produces a small decrease in $R^2$ and increase in RMSE as $\sigma_{\ln b}$ increases from $0$ to $0.5$ (Table~\ref{tab:constant_pressure_statistics}). 
Mean realization-level pressure bias is small in every ensemble, and none of the ensembles shows evidence of a systematic mean bias ($p>0.39$).  
Qualitatively, the corresponding spatial pressure fields also show similar pressure gradient trends between the meshed DFN and \textsc{BiGraFV} (Figure \ref{fig5} left and \ref{fig6}). 
In the paired-pressure comparison, fracture pressures cluster tightly around the 1:1 relationship (Figure \ref{fig5} upper right and \ref{fig6}). 
The residuals are concentrated near zero (Figure~\ref{fig5} bottom right and \ref{fig6}) indicating that the disagreement between the two representations is dominated by fracture-scale deviations rather than a systematic pressure offset.

\begin{table*}[htbp]
\centering
\caption{Pressure agreement for the constant-size network ensembles.}
\label{tab:constant_pressure_statistics}
\scriptsize
\renewcommand{\arraystretch}{1.2}
\begin{tabular}{cccccc}
\toprule
$\boldsymbol{\sigma_{\ln b}}$ &
\textbf{Matched pairs} &
$\mathbf{R^2}$ &
\textbf{RMSE (MPa)} &
\textbf{Mean residual $\pm$ SD (MPa)} &
$\mathbf{p}$ \\
\midrule
0   & 6236 & 0.988481 & 0.03753 & $0.00212\pm0.01547$ & 0.4589 \\
0.3 & 6236 & 0.987586 & 0.04237 & $0.00280\pm0.02011$ & 0.4527 \\
0.5 & 6236 & 0.985732 & 0.04598 & $0.00362\pm0.02298$ & 0.3958 \\
\bottomrule
\end{tabular}
\end{table*}

\begin{figure}[pos=H]
\centering
\includegraphics[width=0.5\textwidth,height=0.5\textheight,keepaspectratio]{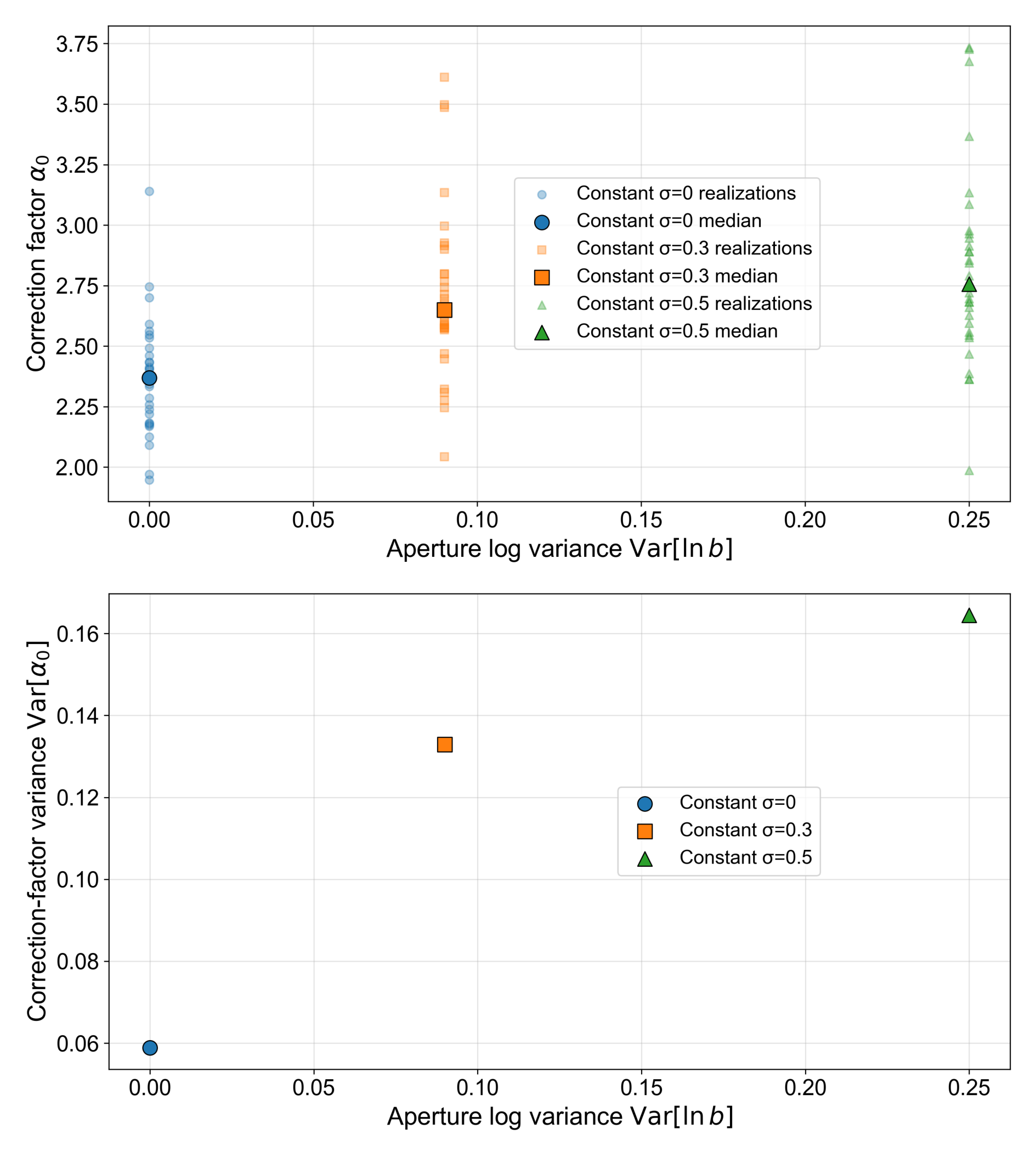}
\caption{Top panel shows the correction factor, $\alpha_0$, for individual realizations and the ensemble median as a function of aperture log variance, $\mathrm{Var}[\ln b]=\sigma^2_{\ln b}(0,0.09,0.25)$. Aperture log variance shows the spread of aperture heterogeneity across the tests. The bottom panel shows the variance of the correction factor, $\mathrm{Var}[\alpha_0]$, across each ensemble. A larger value of correction factor variance means that the factor is less consistent across realizations. The median correction factor increases moderately with aperture heterogeneity, and the variability in the correction factor across realizations increases as aperture heterogeneity increases.}\label{fig7}
\end{figure}

Although the pressure fields agree closely, the uncorrected graph systematically underpredicts the total boundary flow (Table \ref{tab:constant_flow_correction}; Figure \ref{fig7}). 
The correction factor $\alpha_0$ defined in Eq.~\eqref{eq:analytical_permeability_bias_factor} quantifies this discrepancy directly, and can be interpreted as the multiplicative increase in the graph permeability field required to recover the bulk hydraulic conductance of the reference DFN. 
Values of $\alpha_0>1$ indicate that the uncorrected graph is less conductive than the corresponding meshed DFN. 
For the constant-size networks, the median correction factor is approximately 2.37 for the homogeneous-aperture ensemble and increases to 2.65 and 2.76 for $\sigma_{\ln b}=0.3$ and 0.5 (Table~\ref{tab:constant_flow_correction}). 
Before correction, the reduced graph transmits only approximately 36--42\% of the DFN flow under the same imposed pressure difference. 
Since a correction of similar magnitude is required even for the homogeneous-aperture case, $\sigma_{\ln b}=0$, the systematic flow reduction does not arise primarily from aperture heterogeneity. 
Rather, the flow reduction is associated with the dimensional reduction of the DFN to a graph representation.

Aperture heterogeneity adds a secondary, systematic contribution. 
The median correction increases by approximately 12\% from $\sigma_{\ln b}=0$ to 0.3 and by a further 4\% at $\sigma_{\ln b}=0.5$, while the spread of the correction factors across individual realizations also increases, with $\mathrm{Var}[\alpha_0]$ increasing by about a factor of 3 (Table \ref{tab:constant_flow_correction}). 
Figure~\ref{fig7} separates these two effects.   
The center of the correction-factor distribution is set primarily by the graph reduction and shifts moderately upward with aperture heterogeneity (Figure~\ref{fig7} top), while hydraulic heterogeneity more strongly controls how much the bias depends on the particular network realization (Figure~\ref{fig7} bottom). 

\begin{table*}[htbp]
\centering
\caption{Flow-correction statistics for the constant-size network ensembles.}
\label{tab:constant_flow_correction}
\scriptsize
\renewcommand{\arraystretch}{1.2}
\begin{tabular}{cccccc}
\toprule
$\boldsymbol{\sigma_{\ln b}}$ &
\textbf{Median $\alpha_0$} &
\textbf{SD($\alpha_0$)} &
\textbf{Var($\alpha_0$)} &
\textbf{Median $Q_G/Q_D$} &
\textbf{Max corrected flow error (\%)} \\
\midrule
0   & 2.36943 & 0.24266 & 0.05889 & 0.42205 & $3.40\times10^{-7}$ \\
0.3 & 2.65019 & 0.36454 & 0.13289 & 0.37737 & $3.85\times10^{-7}$ \\
0.5 & 2.75588 & 0.40553 & 0.16445 & 0.36292 & $4.55\times10^{-7}$ \\
\bottomrule
\end{tabular}
\end{table*}

\subsubsection{Conservative Tracer Transport}
\label{sec:constant_transport}
\begin{figure}[pos=H]
\centering
\includegraphics[width=1\textwidth,height=1\textheight,keepaspectratio]{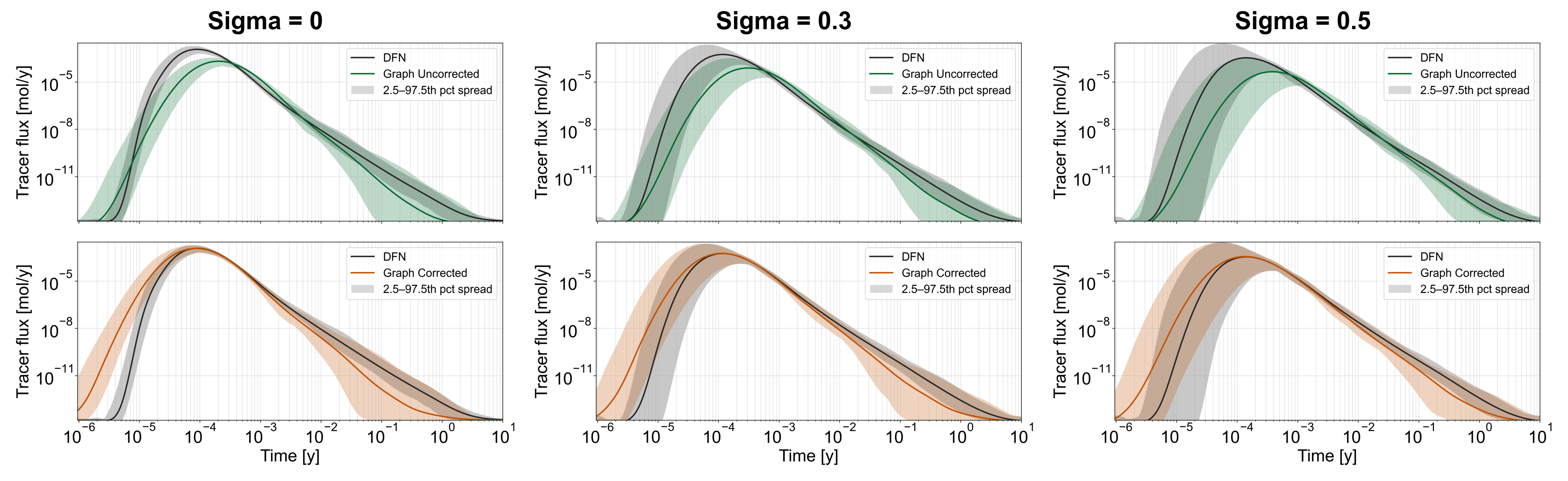}
\caption{Comparison of BTCs between the meshed DFN and \textsc{BiGraFV} (green and orange) simulations across three levels of aperture field heterogeneity ($\sigma_{\ln b}=0$, $0.3$, and $0.5$). Top row shows the uncorrected graph transport solutions (green), while the bottom row shows the flow-bias corrected graph solutions (orange). Shaded regions represent the 2.5th--97.5th percentile interval across the ensemble. The solid line represents that BTC ensemble mean. The uncorrected graph model captures the overall breakthrough timing and late-time tailing but tends to underestimate peak concentrations, while the bias-corrected graph model more closely reproduces the DFN peak behavior while maintaining agreement in the late-time tail.}\label{fig8}
\end{figure}

The uncorrected \textsc{BiGraFV} simulations match the toe and peak timing of the tracer breakthrough better than they reproduce the magnitude and complete temporal distribution of the BTC (Table~\ref{tab:constant_transport_statistics}; Figure~\ref{fig8}). The BTCs are presented as ensemble means and percentile bands for the DFN and uncorrected \textsc{BiGraFV} (Figure~\ref{fig8} top row) and DFN and corrected \textsc{BiGraFV} (Figure~\ref{fig8} bottom row) simulations for each of the three ensembles. 
Table~\ref{tab:constant_transport_statistics} gives the corresponding BTC statistics.
The median first-arrival times the peak timing are close for both the meshed DFN and \textsc{BiGraFV}, but the median peak-flux ratios decrease with $\sigma_{\ln b}$ corresponding to underpredictions in the magnitude of tracer. This behavior is consistent with the lower total boundary flow predicted by the uncorrected graph, which decreases relative to the DFN as aperture heterogeneity increases. The normalized first temporal moment of the BTC is around twice that of the meshed DFN.% so the center of mass of the uncorrected graph BTC occurs approximately two to two-and-a-half times as late. 
The median KS distances are 0.41--0.46 as $\sigma_{\ln b}$ increases. 
% Indicating that the maximum separation between the cumulative normalized BTC distributions is approximately 41-46\% in a typical realization.  

Application of the global flow correction substantially improves both BTC magnitude and temporal shape (Table~\ref{tab:constant_transport_statistics}; Figure~\ref{fig8}). 
Median peak-flux ratios increase to around one for each ensemble, and peak times agree with the DFN at the temporal resolution of the model output for all three ensembles, which is a direct result of the correction factor form. 
First-moment ratios decrease, indicating that the large late-time shift in the uncorrected graph is removed, although the corrected BTCs retain a modest early shift in their temporal center of mass.
The improvement is systematic across individual network realizations. 
Median realization-level KS distances decrease  substantially.

\begin{table*}[htbp]
\centering
\caption{Conservative-tracer breakthrough statistics for the constant-size network ensembles. Ratios are \textsc{BiGraFV}/DFN. Transport statistics are reported as ensemble medians. KS distances are reported as the median [2.5--97.5 percentile] across 30 paired realizations.}
\label{tab:constant_transport_statistics}
\scriptsize
\renewcommand{\arraystretch}{1.25}
\begin{tabular}{clccccc}
\toprule
$\boldsymbol{\sigma_{\ln b}}$ &
\textbf{State} &
\textbf{Peak-flux ratio} &
$\mathbf{|\Delta t_{\mathrm{peak}}|}$ \textbf{(yr)} &
$\mathbf{|\Delta t_{\mathrm{first}}|}$ \textbf{(yr)} &
$\boldsymbol{\bar{t}_{\mathrm{G}}/\bar{t}_{\mathrm{D}}}$ &
\textbf{KS distance} \\
\midrule
0   & Uncorrected & 0.180 & $8.192\times10^{-5}$ & $2.048\times10^{-5}$ & 2.087 & 0.408 [0.298--0.496] \\
    & Corrected   & 0.990 & 0 & $5.120\times10^{-6}$ & 0.898 & 0.0265 [0.0100--0.0914] \\
\midrule
0.3 & Uncorrected & 0.140 & $1.6384\times10^{-4}$ & $4.096\times10^{-5}$ & 2.398 & 0.453 [0.341--0.531] \\
    & Corrected   & 1.005 & 0 & 0 & 0.908 & 0.0245 [0.0100--0.106] \\
\midrule
0.5 & Uncorrected & 0.129 & $2.048\times10^{-4}$ & $4.096\times10^{-5}$ & 2.444 & 0.455 [0.331--0.541] \\
    & Corrected   & 1.003 & 0 & 0 & 0.909 & 0.0228 [0.00704--0.100] \\
\bottomrule
\end{tabular}
\end{table*}

\subsection{Truncated Power-Law Networks}
\label{sec:tpl_network}
The truncated power-law (TPL) networks are used to evaluate \textsc{BiGraFV} under substantially greater geometric, topological, and hydraulic complexity. 
Each realization uses a $100\times50\times50~\mathrm{m}$ domain and the full description of the networks are in Table~\ref{tab:network_parameters}.
Across the 30 realizations, the networks contain $2145.6\pm69.5$ retained fractures, ranging from 2,031 to 2,286. 
A typical DFN contains 1,225,190 control volumes and the corresponding \textsc{BiGraFV} representation contains 2,878. 

\subsubsection{Pressure and Steady-State Flow}
\begin{figure}[pos=H]
\centering
\includegraphics[width=0.75\textwidth,height=0.5\textheight,keepaspectratio]{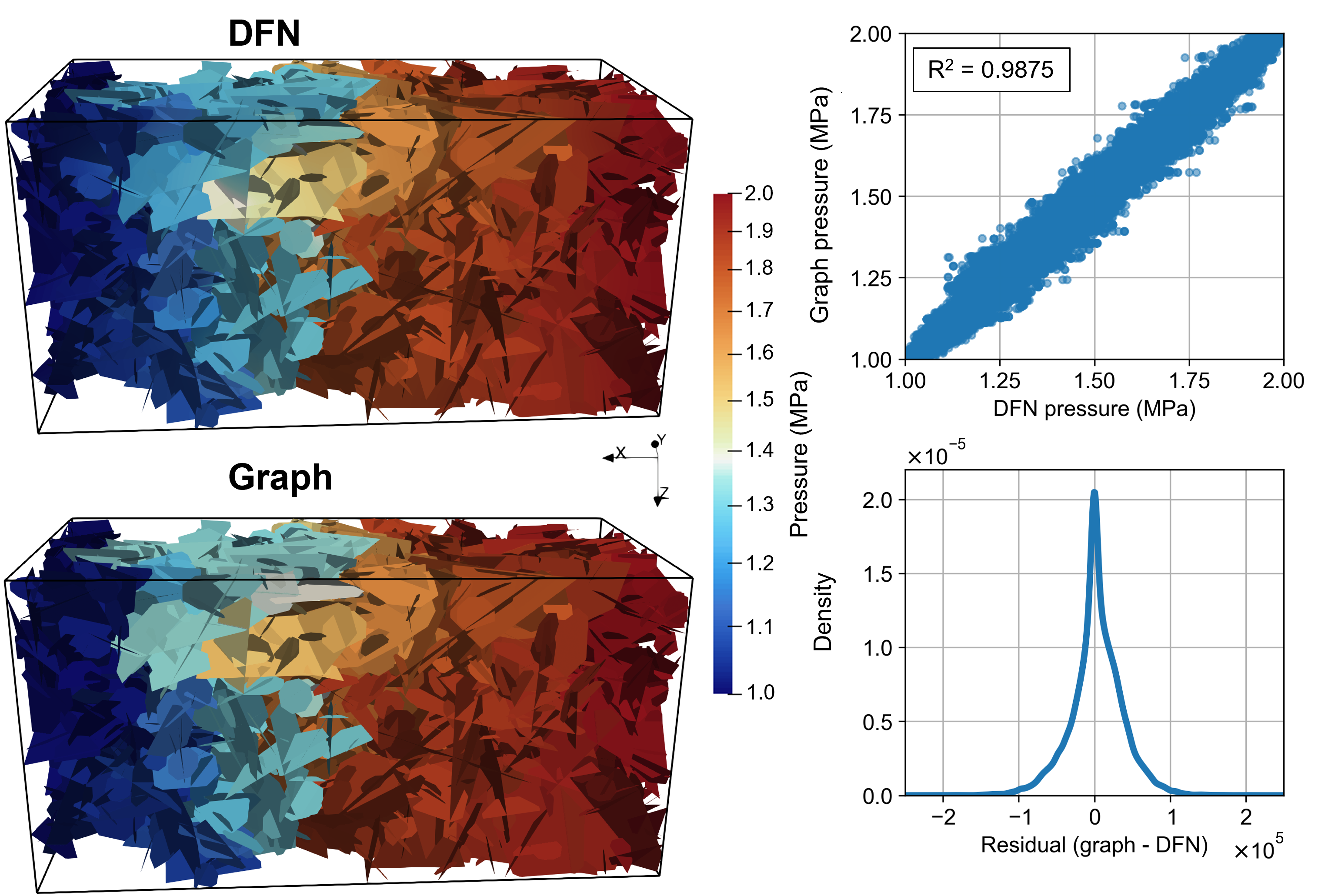}
\caption{Comparison of meshed DFN and \textsc{BiGraFV} pressure solutions for the TPL network ensemble. Left) Representative pressure fields. Top right) Ensemble per-fracture pressure comparison. Bottom right) Distribution of graph--DFN pressure residuals. Both diagnostics show strong agreement between the two models.}\label{fig9}
\end{figure}

\textsc{BiGraFV} reproduces the meshed-DFN pressure solution closely (Table~\ref{tab:tpl_pressure_flow_statistics}; Figure \ref{fig9}). 
Across 64,369 matched fracture-pressure pairs, the pooled comparison gives $R^2=0.9875$, RMSE of $0.03463~\mathrm{MPa}$, and mean realization-level pressure bias is $0.00294\pm0.01335~\mathrm{MPa}$ with no systematic bias across the realizations ($p=0.24$) (Table~\ref{tab:tpl_pressure_flow_statistics}; Figure \ref{fig9} top right). 
Fracture pressures and residuals behave similarly to the constant-sized networks (Figure \ref{fig9} bottom right). 
Similar to the previous simulations, the graph transmits less flow than the DFN without the bias correction (Table~\ref{tab:tpl_pressure_flow_statistics}).

\begin{table}[htbp]
\centering
\caption{Pressure and steady-state flow statistics for the TPL network ensemble. The flow ratio is $Q_{\mathrm{G}}/Q_{\mathrm{D}}$.}
\label{tab:tpl_pressure_flow_statistics}
\small
\renewcommand{\arraystretch}{1.2}
\begin{tabular}{llc}
\toprule
\textbf{Category} & \textbf{Metric} & \textbf{Value} \\
\midrule
Pressure & Matched fracture-pressure pairs & 64,369 \\
         & $R^2$ & 0.9875 \\
         & RMSE (MPa) & 0.03463 \\
         & Mean realization residual $\pm$ SD (MPa)
         & $0.00294\pm0.01335$ \\
         & Bias $p$-value & 0.237 \\
\midrule
Flow & Median uncorrected $Q_G/Q_D$ & 0.457 \\
\bottomrule
\end{tabular}
\end{table}

\subsubsection{Conservative Tracer Transport}
\label{sec:tpl_transport}
\begin{figure}[pos=H]
\centering
\includegraphics[width=0.5\textwidth,height=0.5\textheight,keepaspectratio]{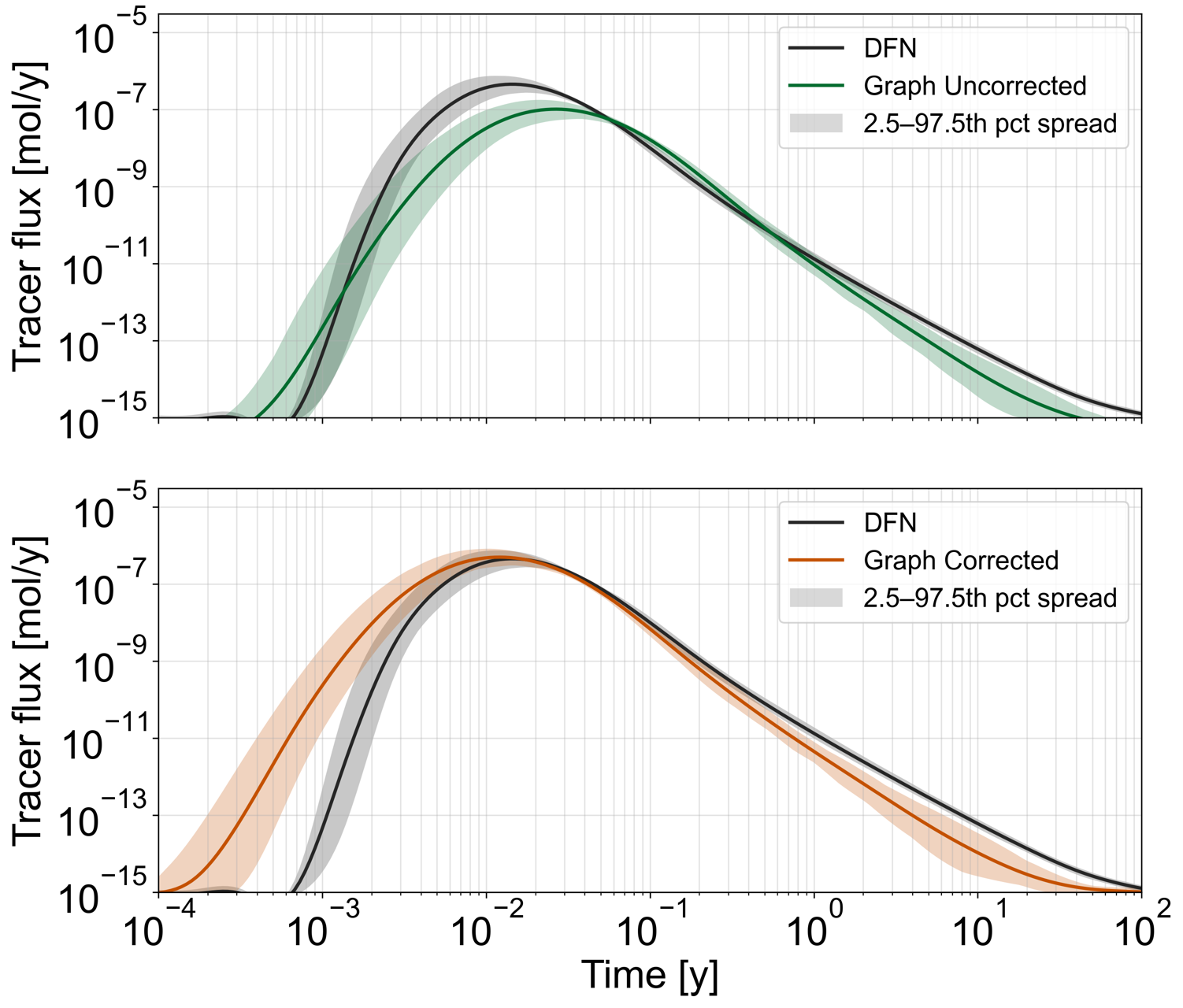}
\caption{Comparison of meshed DFN and \textsc{BiGraFV} ensemble BTCs for the TPL networks. Top) DFN and uncorrected graph conservative tracer BTC. Bottom) DFN and flow-bias corrected graph conservative tracer BTC. Shaded regions denote the 2.5th--97.5th percentile interval. The solid line represents that BTC ensemble mean. The corrected solution more closely reproduces the DFN peak while maintaining agreement in the late-time tail although early breakthrough times are over predicted.}\label{fig10}
\end{figure}

Comparisons of the TPL BTCs show that the uncorrected \textsc{BiGraFV} model captures the first arrival times but underpredicts peak tracer flux and differs in the overall temporal distribution of tracer mass (Table~\ref{tab:tpl_transport_statistics}; Figure \ref{fig10} top). For the uncorrected graph, \textsc{BiGraFV} matches the first arrival but reaches it's peak slightly later than the meshed DFN. The magnitude of the peak is lower for \textsc{BiGraFV} by about 76\% and shifts the center of mass of the BTC later. Furthermore, the median KS distance for the uncorrected graph is 0.315, a difference in the cumulative BTCs of approximately 31 percentage points.

The TPL networks follow the same pattern as the constant-sized networks when the flow bias correction is included (Table~\ref{tab:tpl_transport_statistics}; Figure~\ref{fig10} bottom). 
The median peak-flux ratio increases, changing the uncorrected under prediction into modest over prediction. The corrected peak time agrees with the meshed DFN and the median absolute first-arrival difference is small. The correction removes the late-time shift of the uncorrected graph, although the temporal center of mass is now modestly earlier than in the meshed DFN, consistent with the earlier breakthrough and sharper toe observed in the corrected BTC (Figure~\ref{fig10}, bottom). The median realization-level KS distance decreases from 32 to 9 percentage points.

\begin{table*}[htbp]
\centering
\caption{Conservative-tracer breakthrough statistics for the TPL network ensemble. Ratios are \textsc{BiGraFV}/DFN. Transport statistics are reported as ensemble medians. KS distances are reported as the median [2.5--97.5 percentile] across 30 paired realizations.}
\label{tab:tpl_transport_statistics}
\scriptsize
\renewcommand{\arraystretch}{1.25}
\begin{tabular}{lccccc}
\toprule
\textbf{State} &
\textbf{Peak-flux ratio} &
$\mathbf{|\Delta t_{\mathrm{peak}}|}$ \textbf{(yr)} &
$\mathbf{|\Delta t_{\mathrm{first}}|}$ \textbf{(yr)} &
$\boldsymbol{\bar{t}_{\mathrm{G}}/\bar{t}_{\mathrm{D}}}$ &
\textbf{KS distance} \\
\midrule
Uncorrected & 0.244 & $1.0486\times10^{-2}$ & 0
& 1.760 & 0.315 [0.246--0.363] \\
Corrected & 1.172 & 0 & $2.6214\times10^{-3}$
& 0.813 & 0.0865 [0.0634--0.103] \\
\bottomrule
\end{tabular}
\end{table*}

\clearpage
\subsection{Reactive-Transport Demonstration}
\label{sec:reactive_network} 
The reactive-transport example uses one constant-size realization in an $8\times4\times4~\mathrm{m}$ domain. It uses the same fracture-family construction, orientation distribution, and characteristic fracture size as the constant-size networks, but the smaller domain reduces the computational cost of the meshed-DFN reference. The network contains 13 fractures. 
For this demonstration, we use a prescribed volumetric injection rate $Q_{\mathrm{in}}=41.69~\mathrm{m^{3}\,yr^{-1}}$ to the inflow-boundary and a fixed outflow boundary pressure of 1.0~MPa. 
This rate was chosen as it is the initial DFN flow under 0.1~MPa pressure difference using a prescribed pressure boundary condition.
Under this boundary condition the global correction of Section~\ref{sec:biasCorrection} has no effect on the flow field and a single graph solution is reported.
This boundary condition was chosen to impose a constant incoming volumetric flow rate throughout the simulation, even as minerals are dissolved and the effective permeability of the domain changes.   

The chemical system is constructed so that injected fluid promotes gypsum dissolution and subsequent calcite precipitation. Gypsum dissolution is represented by
\begin{equation}
\mathrm{CaSO_4 \cdot 2H_2O}
\rightleftharpoons
\mathrm{Ca^{2+}}
+
\mathrm{SO_4^{2-}}
+
2\mathrm{H_2O},
\end{equation}
while calcite reaction is represented by
\begin{equation}
\mathrm{CaCO_3}
+
\mathrm{H^+}
\rightleftharpoons
\mathrm{Ca^{2+}}
+
\mathrm{HCO_3^-}.
\end{equation}
The thermodynamic and kinetic parameters are summarized in Table~\ref{tab:reactive_transport_parameters}.

\begin{figure}[pos=H]
\centering
\includegraphics[width=1\textwidth,height=0.5\textheight,keepaspectratio]{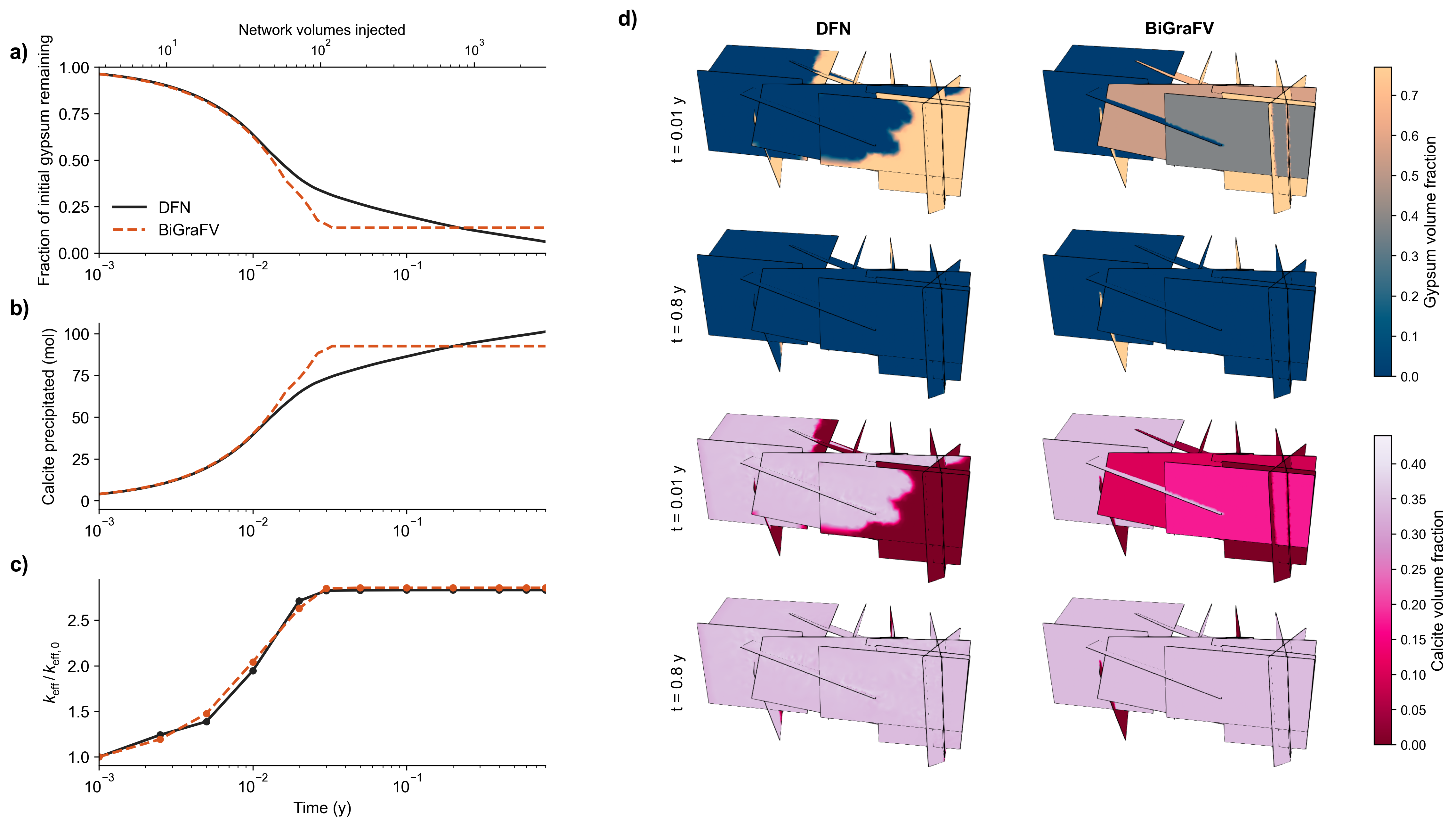}
\caption{Comparison of DFN and \textsc{BiGraFV} reactive transport under a constant injection rate. a) Fraction of the initial remaining, b) total calcite precipitated and c) network effective permeability relative to its initial value, against time on a logarithmic axis. The upper axis gives the number of network pore volumes injected. The effective permeability is evaluated from a steady pressure-only solution of each saved mineral state (dots). The flow-corrected graph is identical to the uncorrected graph under this boundary condition and is not shown separately. d) Gypsum (top two rows) and calcite (bottom two rows) volume fractions at 0.01~yr, near the time at which half of the gypsum has dissolved, and at 0.8~yr. Initially every fracture contains a gypsum volume fraction of 0.77 and no calcite. The graph reproduces the bulk reaction but leaves gypsum undissolved in two stagnant dead end fractures, while the DFN continues to dissolve them throughout the simulation.}\label{fig11}
\end{figure}

The graph simulation reproduces the overall pattern of gypsum dissolution and calcite precipitation as well as the timing of the bulk reaction closely (Figure~\ref{fig11}a,b; Table~\ref{tab:reactive_results}). Figure \ref{fig11} shows the chemical and hydraulic evolution of the modeled system as (a) gypsum dissolves and (b) calcite precipitates along with the (c) effective permeability and the (d) spatial relationships of minerals in the meshed DFN and \textsc{BiGraFV} model. 
For the first half of the reaction, the two models are nearly indistinguishable (Figure \ref{fig11} a,b,c). Once half of the initial gypsum is dissolved, around 0.01~yr in both models, there is a difference of only ~1\% in both gypsum and calcite (Table~\ref{tab:reactive_results}). 
The spatial pattern of alteration at this point is also similar. 
In both models, the dissolution front advances from the inflow boundary through the same connected fractures, and calcite precipitates where gypsum has been removed (Figure~\ref{fig11}d, t=0.01~yr). 
In the graph, each fracture is altered uniformly, so the front within an individual fracture is represented by a fracture-averaged volume fraction.

The two models diverge later in the simulation. 
By 0.033~yr, the graph has completed it's reaction with gypsum and calcite to within 0.01~mol of their final value. 
The DFN reacts slower for the remainder of the simulation, reaching 93.9\% dissolved and 101.15 mol of precipated calcite at the end (Table~\ref{tab:reactive_results}). 
However, the effective permeability of the network evolves almost identically in the two models (Figure~\ref{fig11}c). $k_{\mathrm{eff}}/k_{\mathrm{eff},0}$ rises from 1 to approximately 2.8 as the reactions progress.

The remaining gypsum in the graph is in two small dead end fractures. 
As single control volumes, these fractures carry no advective flux and they retain their initial gypsum volume fraction for the entire simulation (Figure~\ref{fig11}d, t=0.8~yr). 
In the DFN, the same fractures exchange solute with the flowing network across their intersections.
In one flowing fracture the graph removes all gypsum by 0.03~yr, while the DFN retains a mean volume fraction of 0.36 at 0.03~yr and 0.06 at 0.8~yr.

These results indicate that \textsc{BiGraFV} captures the dominant geochemical response and spatial reaction patterns even though there is some discrepancy in the rate of mineral alteration attributed mostly to intrafracture variability captured by the meshed DFN but missed in a single control volume representation. 

\begin{table*}[htbp]
\centering
\caption{Chemical system and reactive transport parameters used in the PFLOTRAN simulations. 
Equilibrium constants are reported at $25^{\circ}$C.}
\label{tab:reactive_transport_parameters}
\begin{tabular}{llccc}
\hline
\textbf{Category} & \textbf{Species/Parameter} &
\textbf{Initial condition} &
\textbf{Injection condition} &
\textbf{Value/Model parameter} \\
\hline

\multicolumn{5}{l}{\textit{A. Aqueous chemical system}} \\
\hline
Aqueous & pH &
7.00 &
11.11 &
-- \\

Aqueous & Na$^+$ &
$1.0\times10^{-10}$ M &
0.20 M &
-- \\

Aqueous & CO$_3^{2-}$ &
$1.0\times10^{-10}$ M &
0.10 M &
-- \\

Aqueous & Ca$^{2+}$ &
$1.0\times10^{-10}$ M &
Calcite equilibrium$^{a}$ &
-- \\

Aqueous & SO$_4^{2-}$ &
$1.0\times10^{-10}$ M &
$1.0\times10^{-10}$ M &
-- \\

\hline
\multicolumn{5}{l}{\textit{B. Mineral thermodynamic and kinetic parameters}} \\
\hline
Gypsum &
Initial mineral volume fraction &
\multicolumn{2}{c}{--} &
0.77 \\

Gypsum &
$\log K_{25^\circ\mathrm{C}}$ &
\multicolumn{2}{c}{--} &
$-4.4823$ \\

Gypsum &
Kinetic rate constant, $k$ &
\multicolumn{2}{c}{--} &
$7.38\times10^{-5}$ mol m$^{-2}$ s$^{-1}$ \\

Gypsum &
Specific surface area &
\multicolumn{2}{c}{--} &
750 m$^2$ kg$^{-1}$ \\

Gypsum &
Surface-area exponent &
\multicolumn{2}{c}{--} &
0.6667 \\[2pt]

Calcite &
Initial mineral volume fraction &
\multicolumn{2}{c}{--} &
0.0 \\

Calcite &
$\log K_{25^\circ\mathrm{C}}$ &
\multicolumn{2}{c}{--} &
1.8487 \\

Calcite &
Kinetic rate constant, $k$ &
\multicolumn{2}{c}{--} &
$2.29\times10^{-5}$ mol m$^{-2}$ s$^{-1}$ \\

Calcite &
Specific surface area &
\multicolumn{2}{c}{--} &
200 m$^2$ m$^{-3}$ \\

Calcite &
Surface-area exponent &
\multicolumn{2}{c}{--} &
0.6667 \\

\hline
\end{tabular}

\begin{flushleft}
\footnotesize
$^{a}$The injected Ca$^{2+}$ concentration was constrained by equilibrium
with calcite in PFLOTRAN.

The primary aqueous components were H$^+$, CO$_3^{2-}$, Ca$^{2+}$,
Na$^+$, and SO$_4^{2-}$. Secondary aqueous species included OH$^-$,
HCO$_3^-$, CO$_2$(aq), CaCO$_3$(aq), CaHCO$_3^+$, CaOH$^+$,
NaCO$_3^-$, CaSO$_4$(aq), HSO$_4^-$, NaSO$_4^-$,
H$_2$SO$_4$(aq), and NaHCO$_3$(aq). CO$_2$(g) was included as a
passive gas species.

Mineral kinetic rate constants correspond to the transition-state-theory
rate law implemented in PFLOTRAN. The direction of net mineral reaction
(dissolution or precipitation) is determined by the mineral saturation state.
The specified mineral surface-area relationship was
$A_m/A_m^0=(\phi_m/\phi_m^0)^{0.6667}$.
\end{flushleft}
\end{table*}

\begin{table*}[htbp]
\centering
\caption{Reactive-transport results for the single-realization demonstration under a constant injection rate, evaluated at 0.01~yr, near the time at which half of the gypsum has dissolved; at 0.05~yr, the first saved state after the graph has completed its reaction; and at 0.8~yr, the end of the simulation. The dissolved fraction is the gypsum removed relative to the initial inventory of 118.14~mol. Differences are graph minus DFN, in percentage points (pp) for the dissolved fraction and relative to the DFN; otherwise positive values indicate that the graph is further advanced.}
\label{tab:reactive_results}
\scriptsize
\renewcommand{\arraystretch}{1.2}
\begin{tabular}{lccccccccc}
\toprule
& \multicolumn{3}{c}{\textbf{0.01 yr}} & \multicolumn{3}{c}{\textbf{0.05 yr}} & \multicolumn{3}{c}{\textbf{0.8 yr}} \\
\cmidrule(lr){2-4}\cmidrule(lr){5-7}\cmidrule(lr){8-10}
\textbf{Quantity} & \textbf{DFN} & \textbf{Graph} & \textbf{Diff.} & \textbf{DFN} & \textbf{Graph} & \textbf{Diff.} & \textbf{DFN} & \textbf{Graph} & \textbf{Diff.} \\
\midrule
Gypsum dissolved (fraction of initial) & 0.363 & 0.373 & $+1.0$~pp & 0.737 & 0.864 & $+12.7$~pp & 0.939 & 0.864 & $-7.5$~pp \\
Calcite precipitated (mol)             & 39.35 & 39.92 & $+1.4\%$  & 79.47 & 92.49 & $+16.4\%$  & 101.15 & 92.49 & $-8.6\%$ \\
$k_{\mathrm{eff}}/k_{\mathrm{eff},0}$   & 1.944 & 2.042 & $+5.1\%$  & 2.829 & 2.854 & $+0.9\%$   & 2.831 & 2.854 & $+0.8\%$ \\
\bottomrule
\end{tabular}
\end{table*}

\clearpage
\subsection{Computational Speedup of the \textsc{BiGraFV} Algorithm}\label{resultsbigrafv}
\begin{figure}[pos=H]
\centering
\includegraphics[width=0.5\textwidth,height=0.5\textheight,keepaspectratio]{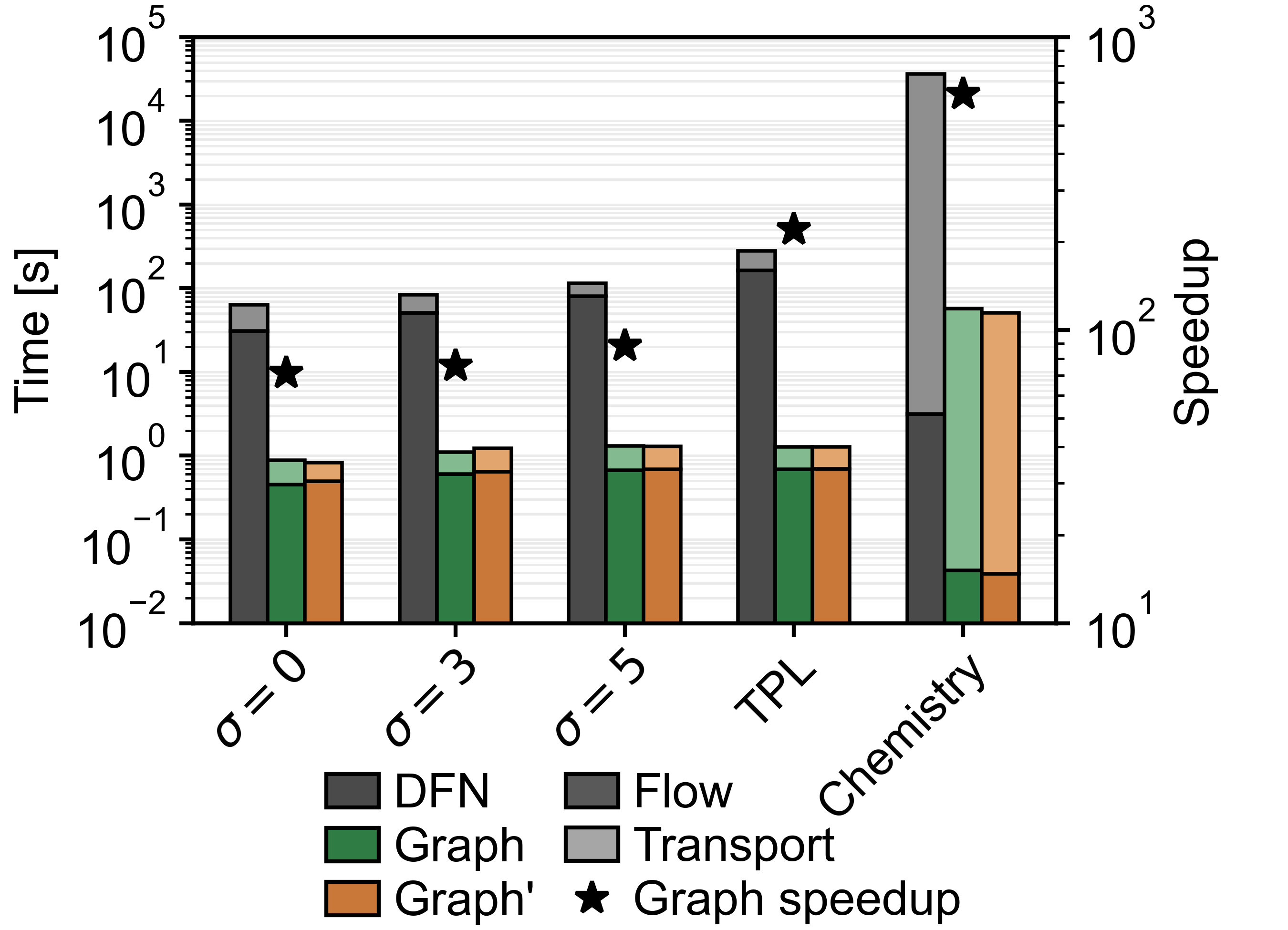}
\caption{Comparison of flow and transport computational times for meshed DFN and \textsc{BiGraFV} across the constant-size, TPL, and reactive transport cases, excluding network generation and meshing. Stacked bars show the flow and transport runtimes, while stars indicate the \textsc{BiGraFV} speedu relative to the meshed DFN. Speedups increase from 71.4$\times$ for the $\sigma=0$ case to 220.7$\times$ for the TPL networks and 640.4$\times$ for the reactive transport simulation.}\label{fig12}
\end{figure}

The graph-based simulations require substantially less computational time than the corresponding meshed DFN simulations across all scenarios.
The speedup times are presented in Figure \ref{fig12}. 
Flow and transport runtimes were compared separately from network generation and meshing costs since \textsc{BiGraFV} does not need a computational mesh. 
The reported speedup represents the reduction in PFLOTRAN solution time only. 
For the constant-size networks, \textsc{BiGraFV} runtimes were consistently near 1~s. This resulted in speedups of 71.4$\times$, 75.5$\times$, and 88.5$\times$, respectively.

The computational efficiency becomes more pronounced as the networks become larger or the flow and transport becomes more challenging. 
The TPL simulations required around 1.27~s for \textsc{BiGraFV} corresponding to a 220.7$\times$ speedup against the meshed DFNs. 
The largest improvement is observed for the reactive transport simulation, where the \textsc{BiGraFV} simulation took only 57.2~s, yielding a 640.4$\times$ speedup.  
Overall, these results show that the computational advantage of \textsc{BiGraFV} increases as the cost and complexity of the corresponding DFN simulation increase.
%\clearpage

 \section{Exposition}\label{Exposition}
We demonstrate the capabilities of \textsc{BiGraFV} for large scale fracture network modeling by presenting a hydrostatic flow simulations in a $2000\times2000\times600~\mathrm{m}$ domain and contains 257,665 fractures, which is computational infeasible with a high-fidelity DFN. 
The network is based on the Forsmark site in Sweden~\citep{SKB2010SRData}, a potential long term host site for spent nuclear fuel.
It contains three depth intervals (elevations $0$ to $-200~\mathrm{m}$, $-200$ to $-400~\mathrm{m}$, and $-400$ to $-600~\mathrm{m}$) with five fracture sets in each interval aligned general directions of north-south, north-east, north-west, east-west, and subhorizontal. 
Length distributions follow a truncated power-law with various exponents but a constant minimum and maximum radius ($r_{\min}= 5$ and $r_{\max}$ = 564).
The fracture intensity of each set varies between sets and across the intervals, sparser with increased depth. 
Specific details of the site model are found in Table 6-75 of ~\citep{SKB2010SRData}. 

\begin{figure}[pos=H]
\centering
\includegraphics[
    width=0.75\textwidth,
    height=0.5\textheight,
    keepaspectratio
]{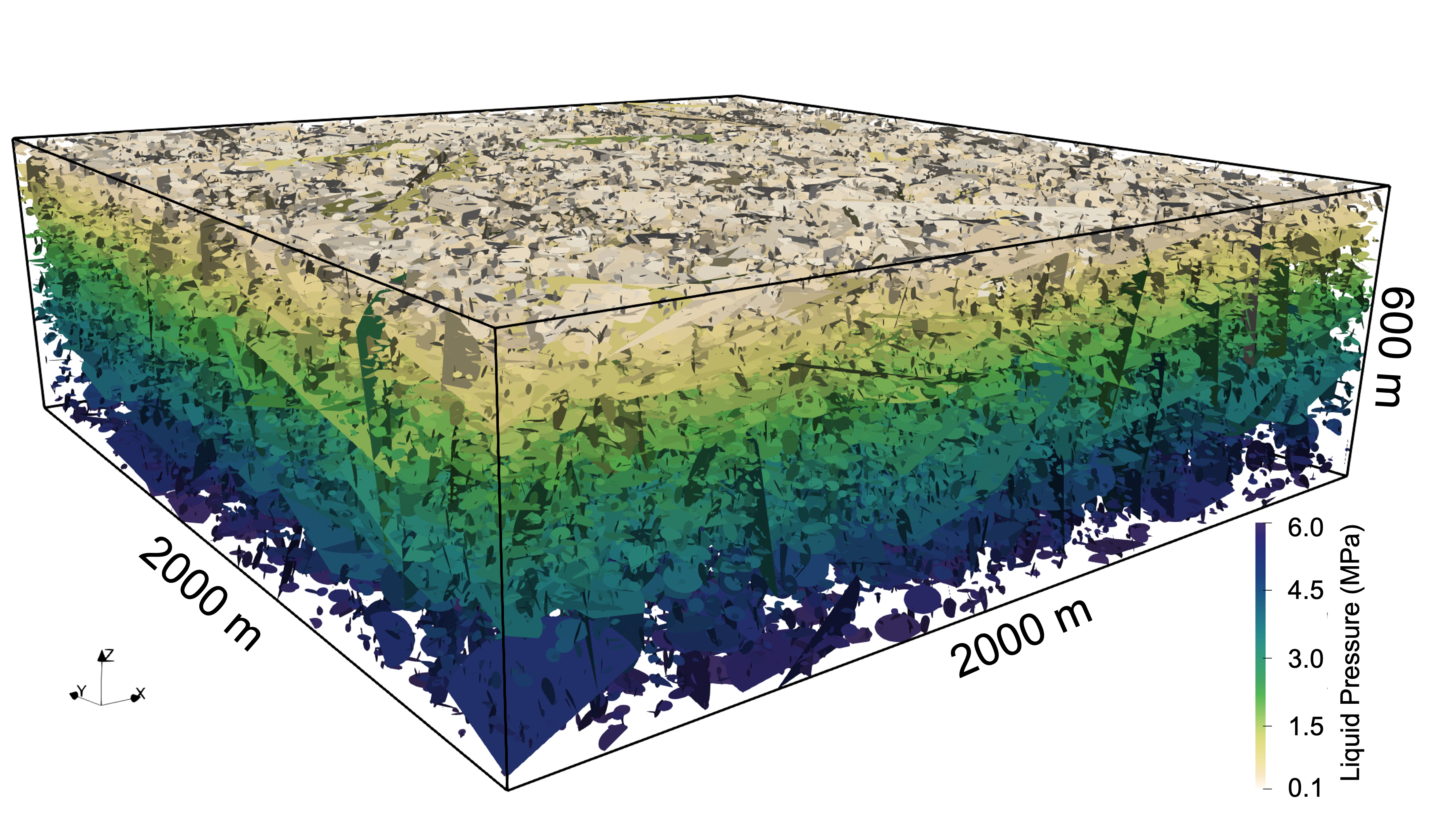}
\caption{Fracture-network based on the Forsmark site in Sweden ~\citep{SKB2010SRData}. Fractures are colored by hydrostatic liquid-pressure solution. The realization contains 257,665 fractures within a $2000\times2000\times600~\mathrm{m}$ domain.}
\label{fig:forsmark_exposition}
\end{figure}

Figure~\ref{fig:forsmark_exposition} shows steady hydrostatic pressure conditions in the network determined using \textsc{PFLOTRAN}, assuming the top of the domain is the surface with atmospheric pressure. 
The resulting pressure field exhibits the expected increase in liquid pressure with depth across the fracture network. 
Total run time was $\sim$30 min using a Macbook 14-core M4 Pro with 24 GB of memory with $\sim$10 min spent generating the network and computing the geometric coefficients and $\sim$20 min computing the flow solution. 

\section{Discussion and Conclusions}\label{Discussion}

\subsection{Generality}
The derivation and proofs of \textsc{BiGraFV} are general, in that the method was formally shown to produce a provably valid TPFV mesh.
This marks an important distinction from other graph/channel-bassed reductions of DFN models,\citep{cacas1990a,park2002determination,Karra2018,Doolaeghe2020}, which are tied to the specific physics they were built to resolve. 
Because \textsc{BiGraFV} instead produces a provably valid TPFV mesh, it inherits the full range of physics supported by any two-point flux finite-volume code, not merely the flow or transport problem the reduction was originally designed to solve.
As a result, the geometric coefficients it generates, control volumes, face properties, and connection transmissibilities, are compatible with any code that uses a two-point flux finite-volume discretization scheme, not just the one used here.
We opted to use \textsc{PFLOTRAN} for our verification examples, but other codes with mature reactive-transport, multiphase, or thermal-hydrological-mechanical capability, such as \textsc{FEHM} and the \textsc{TOUGH} family of codes (e.g., \textsc{TOUGH3}, \textsc{TOUGH+}, \textsc{TOUGHREACT}), could be used directly once the geometric coefficients are correctly formatted.
\textsc{BiGraFV} therefore provides a scalable pathway for fracture network modeling to access decades of validated, legacy coupled-process capability without reimplementing it, and an avenue for those physics models to resolve complex phenomena at fracture-network scales that were previously out of reach.

Beyond solve cost, \textsc{BiGraFV} sidesteps a separate and often underappreciated bottleneck, mesh generation of discrete fracture networks. 
High-fidelity DFN meshing becomes difficult or fails outright as fracture and intersection density grow, intersection angles become shallow, or intersection lengths shrink toward degeneracy, all of which commonly force small, poorly conditioned mesh elements or prevent a conforming mesh from being generated at all. 
The inputs are the bipartite graph connectivity and the resulting projected face geometry, not surface mesh. 
Consequently, \textsc{BiGraFV} can represent network geometries that are difficult or impossible to mesh, which is a distinct contribution from simply reducing the cost of simulating a network that could already be meshed.

A powerful aspect of \textsc{BiGraFV} is that one can rapidly gain intuition about the behavior of complex systems in fractured media at relatively low cost, the multiple order of magnitude reduction in solution time relative to the fully resolved DFN. 
High-fidelity DFN models are typically limited in the number of fractures they can resolve with reasonable computing resources and even with high performance computing resources. 
As the complexity of the coupled processes being considered grows, the number of required degrees of freedom grows correspondingly. 
With more complex chemical scenarios, the number of chemical species drastically expands. 
Likewise, as one considers multi-phase flows, the number of phases, their components, and the complexity of the equation of state also put a heavier burden on computing resources. 
In both cases, the size of the resulting linear system grows drastically. 
\textsc{BiGraFV} reduces the overall burden of many such scenarios and, in doing so, opens an avenue to explore a host of previously intractable questions in fractured media.

Lower per-realization cost also changes that classes of analysis that are tractable. 
Global sensitivity analysis and large-ensemble uncertainty quantification typically require hundreds to thousands of forward model evaluations, which is infeasible with full-fidelity DFN reactive transport.
Such considerations are possible if each realization costs orders of magnitude less. 
The same reduction in cost makes it practicable to embed \textsc{BiGraFV} within an inversion or data-assimilation loop, e.g., Markov chain Monte Carlo or ensemble-based history matching against field pressure or tracer data, for parameter estimation problems that are infeasible with high-fidelity DFN models.

It is worth emphasizing that the fidelity of \textsc{BiGraFV} simulations is necessarily lower than that of their high-fidelity DFN counterparts.
Nonetheless, \textsc{BiGraFV} can serve as a key component of conceptual model development.
Preliminary intuition into the relative impact and interplay of coupled processes at large scales can be gleaned cheaply and used to reduce conceptual uncertainty and narrow the space that must be explored with high-fidelity models, i.e., \textsc{BiGraFV} can help determine what does not need to be considered in detail, without incurring the computational burden of doing so directly.

Finally, because the bipartite graph is \textsc{BiGraFV}'s native representation rather than a derived abstraction, it is also a natural input structure for graph-based machine learning methods. 
Fracture and intersection attributes, geometric, hydraulic, and compositional, map directly onto node and edge features of a graph neural network, suggesting a path toward hybrid physics-ML surrogates for fracture flow and reactive transport trained on large numbers of cheaply generated \textsc{BiGraFV} realizations, rather than on a comparatively small number of expensive high-fidelity DFN simulations.

\subsection{Advantages and Limitations of the Methodology}
The primary advantage of \textsc{BiGraFV} is its ability to retain the topology and dominant hydraulic behavior of a meshed DFN while substantially reducing model complexity. 
This allows large fracture networks to be represented explicitly while reducing the number of control volumes required for flow and transport calculations. 
The resulting computational savings are particularly valuable for ensemble modeling and uncertainty quantification that require repeated simulations and expensive reactive transport solutions. 
The Forsmark-scale example demonstrates the feasibility of applying this reduced representation to large, explicitly defined fracture networks that would be computationally challenging to resolve using a conventional meshed DFN.

The model comparisons suggest that accurate reduced-order modeling requires both preservation of network-scale hydraulic connectivity and appropriate treatment of the processes lost through fracture-scale averaging. Fracture connectivity, hydraulic properties, and control-volume storage represent much of the information necessary to reproduce network-scale transport behavior. 
However, assigning a single pressure and concentration to each fracture leads to simplifications of intrafracture processes. 
These simplifications contribute to different sources of error. Unresolved hydraulic resistance can affect total volumetric flow, while the loss of local velocity and concentration variations can influence early breakthrough and reactive behavior.

Future work will develop the flow-bias correction independently of a meshed DFN reference solution.
This limitation primarily affects pressure-driven simulations, since prescribing the total flow rate removes the need to correct the graph's domain-scale volumetric flow. 
The systematic nature of the observed bias suggests that the correction may be related to fracture size, aperture heterogeneity, intersection geometry, and network connectivity. 
Developing a predictive relationship using properties available directly from the fracture network or graph would remove the need for calibration against a high-fidelity flow solution. 
Establishing the transferability of such a correction across network geometries and scales is particularly important for field-scale applications, where constructing and solving an equivalent meshed DFN may be computationally impractical.

The computational efficiency of \textsc{BiGraFV} provides a useful alternative to high-fidelity DFNs. 
Large ensembles of candidate fracture networks can be simulated rapidly to explore the influence of network topology, hydraulic properties, and uncertainty in flow and transport behavior.  
These simulations could be used as a screening step to identify networks or parameter sets of interest, after which a smaller number of fully resolved DFN simulations could be performed. 
In applications where network-scale behavior is the primary quantity of interest, the reduced-physics solution may itself provide sufficient accuracy.

\subsection{Flow and Conservative Transport}
The strong agreement between the meshed DFN and the \textsc{BiGraFV} flow solutions indicates that the reduced-order \textsc{BiGraFV} is capable of accurately representing flow in complex fracture networks. The implication is that a single control volume is sufficient, at least for flow, without resolving intrafracture variability. The same behavior is observed across networks with markedly different fracture-size and spatial distributions indicating that the underlying graph representation retains the dominant topology and hydraulic behavior. However, agreement between pressure solutions did not necessarily equate to agreement in transport solutions. 

The primary discrepancy in the uncorrected graph transport simulations occurs near peak breakthrough with differences in both peak magnitude and timing, with similar responses from both the constant-sized and TPL networks. 
% This bias is likely only in the global conductance and not the topology of the graph mdoel because of the strong pressure solution agreement obtained before correction and by the substantial improvement in all transport parameters after the single-scalar flow bias is implemented. 
Overall, these results indicate that \textsc{BiGraFV} provides an effective reduced-order representation of flow and conservative transport. The primary limitation identified arises from the initial estimation of domain-scale volumetric flow rather than from the lower fidelity representation of the graph. 

\subsection{Geochemical Processes} 
\textsc{BiGraFV} reproduces the progression of the dissolution front through the connected fractures.
It captured the primary flow paths that control where reactions occur within the network.
The differences between the meshed DFN and \textsc{BiGraFV} are consistent with the simplifications introduced by representing each fracture as a single control volume. 
Within the meshed DFN, pressure, velocity, and concentration vary along an individual fracture and along each intersection. 
The graph represents these quantities using fracture-scale values. 
Local concentration gradients, mixing, and slow exchange with poorly flushed regions are not explicitly resolved. 

Nevertheless, the ability of \textsc{BiGraFV} to reproduce the mineral reactions along the flowing network is encouraging for reduced-order reactive transport modeling. 
For applications focused on ensemble behavior, the rate of alteration along flow paths, or changes in network permeability, resolving every within-fracture concentration gradient may not be necessary. 
Applications in which slow exchange with dead end or poorly flushed fractures controls the long-term mineral budget will require an additional representation of that exchange. 
The results therefore suggest that the graph formulation can provide a useful approximation of network-scale reactive transport while substantially reducing the computational expense associated with fully resolved DFN simulations.

\subsection{Concluding Remarks}
In this study, we present a generalizable method for simulating flow and transport in fractured systems using a TPFA discretization.
By representing DFN-derived fracture networks as bipartite graphs, \textsc{BiGraFV} reduces model complexity without removing the network topology and hydraulic structure that control network-scale transport. Importantly, the resulting geometric coefficients are compatible with existing TPFA-based numerical frameworks, allowing \textsc{BiGraFV} to utilize established simulators (e.g. {\sc PFLOTRAN}, {\sc FEHM}, {\sc TOUGH}) rather than developing new ones. Across networks of increasing geometric and hydraulic complexity, \textsc{BiGraFV} reproduced the dominant pressure, conservative transport, and reactive transport behavior of high-fidelity DFN simulations while substantially reducing computational cost. 
Beyond the paired validation cases, a Forsmark-inspired realization containing 257,665 fractures demonstrates that the same graph-based workflow can be extended to field-scale networks for which an equivalent solution-quality meshed DFN calculation is computationally impractical. The computational savings and demonstrated field-scale capabilities showcase the potential of \textsc{BiGraFV} for investigating processes in fractured geological systems that would be difficult to achieve using fully resolved DFN approaches. By utilizing the multiphysics capabilities of existing TPFA-based simulators, \textsc{BiGraFV} may be capable of large-scale applications such as predicting tracer and thermal breakthrough in fractured geothermal reservoirs, evaluating multiphase fluid migration and mineral trapping during geological carbon sequestration, assessing radionuclide migration in long-term nuclear waste storage, and geostatistical ensemble modeling of contaminant transport through fractured rock. \textsc{BiGraFV} provides opportunities to evaluate how uncertainty in model parameters influences these application-specific predictions through ensemble modeling. 

\section*{Code availability Section}
The \textsc{BiGraFV} algorithm will be fully integrated into the \textsc{dfnWorks} environment and will be available open-source at https://github.com/lanl/dfnWorks. Upon acceptance of this manuscript, we will publish the source files to the GitHub and will note the release number for reference.

\section*{Declaration of competing interest}
The authors declare that they have no known competing financial interests or personal relationships that could have appeared to influence the work reported in this paper.

\section*{Acknowledgments}
This material is based on work supported by the National Science Foundation Earth Sciences Postdoctoral Fellowship Grant \#2518475. Any opinions, findings, and conclusions or recommendations expressed in this material are those of the author(s) and do not necessarily reflect the views of the National Science Foundation.
JDH thanks the Department of Energy (DOE) Basic Energy Sciences program (LANLE3W1) for support. 
Los Alamos National Laboratory is operated by Triad National Security, LLC, for the National Nuclear Security Administration of U.S. Department of Energy (Contract No. 89233218CNA000001).
ANS acknowledges support from the Center for Subsurface Signals and Permeability (CUSSP), an Energy Earthshot Research Center funded by the U.S. Department of Energy (DOE), Office of Science (FWP 81834). 
The software used for the simulations, {\sc dfnWorks}, is open source and can be obtained at \url{https://dfnworks.lanl.gov/}. 
Los Alamos Unclassified Release Number : LA-UR-26-30548.

\section*{Declaration of Generative AI and AI-assisted technologies in the writing process}
During the preparation of this work, the authors used Claude (Anthropic) to assist in reviewing and refining the presentation of the mathematical equations, proofs, LaTeX tables and formatting, including checking logical consistency, notation, and cross-references.
Claude Code was used for documentation (Sphinx format) and integration of \textsc{BiGraFV} source-code into \textsc{dfnWorks}. 
After using this tool, the authors reviewed, verified, and edited all mathematical content and take full responsibility for the content of the publication.


\printcredits

\bibliographystyle{cas-model2-names}
% \bibliographystyle{elsarticle-num}

\bibliography{cas-refs}

%\appendix
\end{document}

\let\WriteBookmarks\relax
\def\floatpagepagefraction{1}
\def\textpagefraction{.001}

\shorttitle{}    

\shortauthors{}  

\title [mode = title]{Supplemental Information: BiGraFV: A K-Orthogonal Bipartite Graph Reduction for Scalable Fracture Flow and Reactive Transport Simulation}  

\author[1]{Collin R. Sutton}
\cormark[1]
\ead{Collin.Sutton@Mines.edu}

\credit{Conceptualization, Data curation, Formal analysis, Funding acquisition, Methodology, Software, Validation, Visualization, Writing – original draft, Writing – review \& editing.}

\affiliation[1]{organization={Department of Geology and Geological Engineering, Colorado School of Mines},
                city={Golden},
%               citysep={}, % Uncomment if no comma needed between city and postcode
                state={Colorado},
                postcode={80401}, 
                country={U.S.A.}}

\author[1,2]{Alexis Navarre-Sitchler}

\credit{Conceptualization, Formal analysis, Funding acquisition, Project administration, Resources, Software, Supervision, Writing – review \& editing.}

\author[1,2]{Jeffrey D. Hyman}

\credit{Conceptualization, Formal analysis, Project administration, Resources, Software, Supervision, Writing – review \& editing.}

\affiliation[2]{organization={Los Alamos National Laboratory},
                city={Los Alamos},
                state={New Mexico},
                postcode={87545}, 
                country={U.S.A.}}

\cortext[cor1]{Corresponding author}

\maketitle

% Main text
\section{Introduction}\label{intro}
This section provides the complete derivation and geometric background for the TPFA formulation summarized in Section~2 of the main manuscript, including the finite-volume balance, Delaunay--Voronoi dual construction, and the general $\mathbf{K}$-orthogonality condition. The full derivation for the Global flow bias correction factor is included in Section~2.
\subsection{Two-Point Flux Finite Volume}
Let the physical domain $\Omega \subset \mathbb{R}^d$ be partitioned into a set of structured, nonoverlapping control volumes $\mathcal{T }_h=\{\Omega_i\}_{i=1}^{N_c}$, where $\Omega_i$ denotes the $i$th control volume, $|\Omega_i|$ its volume, and $\mathbf{x}_i$ its centroid. The boundary of the control volume is denoted by $\partial\Omega_i$. If two neighboring control volumes $\Omega_i$ and $\Omega_j$ share a face, that face is denoted by $\sigma_{ij}=\partial\Omega_i\cap\partial\Omega_j$. The face area is $A_{ij}=|\sigma_{ij}|$, its centroid is $\mathbf{x}_{ij}$, and $\mathbf{n}_{ij}$ is the unit normal directed outward from $\Omega_i$ through $\sigma_{ij}$, such that $\mathbf{n}_{ji} = -\mathbf{n}_{ij}$.
For steady, incompressible flow, conservation of fluid volume may be expressed as 
\begin{equation}
\nabla\cdot\mathbf{q}=s,
\label{eq:continuity}
\end{equation}
where $\mathbf{q}$ is the Darcy flux and $s$ is a volumetric source or sink. Integrating Eq.~\eqref{eq:continuity} over the control volume $\Omega_i$ gives 
\begin{equation}
\int_{\Omega_i}\nabla\cdot\mathbf{q}\,dV
=
\int_{\Omega_i}s\,dV.
\label{eq:fv_volume_integral}
\end{equation}
Application of the divergence theorem converts the volume integral into a surface integral, 
\begin{equation}
\int_{\partial\Omega_i}
\mathbf{q}\cdot\mathbf{n}_i\,dA
=
\int_{\Omega_i}s\,dV
\label{eq:fv_surface_integral}
\end{equation}
which transforms the conservation equation \eqref{eq:continuity} into a balance between the net outward flow through the boundary of a control volume and the total source or sink contained within it. The integrated source term can be defined as $S_i=\int_{\Omega_i}s\,dV$ and the volumetric flow rate through an interior face as 
\begin{equation}
Q_{i,\sigma_{ij}}
=
- \int_{\sigma_{ij}}\mathbf{q}\cdot\mathbf{n}_{ij}\,dA.
\label{eq:fv_volumetric_flow_face}
\end{equation}
The control volume balance is obtained by summing the volumetric flow rates over all relevant faces that make up the boundary of control volume $\Omega_i$. Because $Q_{i,\sigma_{ij}}$ is positive for flow into the control volume, the net inward flow is equal to the negative of the integrated source or sink term,
\begin{equation}
\sum_{\sigma_{ij}\subset\partial\Omega_i}Q_{i,\sigma_{ij}}=-S_i,
\label{eq:fv_balance}
\end{equation}
with additional contributions from boundary faces when applicable. Because an interior face is shared by two neighboring control volumes and the corresponding outward unit normals have opposite directions, the flow rate through the shared face satisfies $Q_{j,\sigma_{ij}} = -Q_{i,\sigma_{ij}}$. This local conservation property is inherent in the finite volume formulation and is particularly important for flow and transport problems~\citep{eymard2000,moukalled2016}. 
Equation~\eqref{eq:fv_balance} expresses conservation but does not, by itself, specify how the fluid flux $\mathbf{q}$ depends on the pressure field. A constitutive relationship is required for the flow problem, which for saturated porous media flow is provided by Darcy's law,
\begin{equation}
\mathbf{q}
=
-\frac{\mathbf{K}}{\mu}(\nabla p -\rho \mathbf{g}).
\label{eq:darcy}
\end{equation}
where $p$ is fluid pressure, $\mu$ is dynamic viscosity, $\rho$ is the fluid density (kg m$^{-3}$), and $\mathbf{g}$ is gravitational acceleration (m s$^{-2}$), and permeability is initially assumed isotropic and a piecewise constant within each control volume, such that $\mathbf{K}=K\mathbf{I}$. For succinctness, the gravitational force term ($\rho \mathbf{g}$) is omitted from subsequent derivations and is only used for the exposition simulation. Substituting Eq.~\eqref{eq:darcy} into Eq.~\eqref{eq:fv_volumetric_flow_face} gives the exact volumetric flow through an interior face,
\begin{equation}
Q_{i,\sigma_{ij}}
=
\int_{\sigma_{ij}}
\frac{\mathbf{K}}{\mu}
\nabla p\cdot\mathbf{n}_{ij}\,dA.
\label{eq:exact_face_flux}
\end{equation}
Equation~\eqref{eq:exact_face_flux} is a continuous expression because evaluation of the face flow rate requires knowledge of the pressure gradient over the face. In order to obtain a discrete numerical formulation, pressure is represented by a finite set of unknowns. In the cell centered finite volume formulation adopted here, one pressure unknown is associated with the centroid of each control volume, such that $p_i\approx p(\mathbf{x}_i)$ and $p_j\approx p(\mathbf{x}_j)$ for neighboring cells $\Omega_i$ and $\Omega_j$. A numerical flux approximation is then required to express Eq.~\eqref{eq:exact_face_flux} in terms of these cell centered pressure values.

The two point flux approximation (TPFA) can be derived by considering two neighboring control volumes $\Omega_i$ and $\Omega_j$ that share the face $\sigma_{ij}$. Pressure is determined at the cell centroids. The line connecting the neighboring cell centroids is assumed to be normal to the shared face ($\sigma_{ij}$). The flow path between the two cell centers can be divided into two half-cells separated by an interface pressure $p_{\sigma_{ij}}$. Following the classical reservoir formulation of \citet{azizsettari}, continuity of pressure and flow across the interface gives
\begin{equation}
Q_{i,\sigma_{ij}}
=
A_{ij}\frac{p_{\sigma_{ij}}-p_i}{d_{i,\sigma_{ij}}}\lambda_i
=
A_{ij}\frac{p_j-p_{\sigma_{ij}}}{d_{j,\sigma_{ij}}}\lambda_j,
\label{eq:half_cell_flux}
\end{equation}
where $\lambda_i=K_i/\mu$ for the single-phase formulation considered here, and $d_{i,\sigma_{ij}}$ and $d_{j,\sigma_{ij}}$ are the respective half-cell distances from the cell centroids to the common face. Eliminating the interface pressure yields the distance-weighted harmonic mean
\begin{equation}
\lambda_{\sigma_{ij}}
=
\frac{
d_{i,\sigma_{ij}}+d_{j,\sigma_{ij}}
}{
\dfrac{d_{i,\sigma_{ij}}}{\lambda_i}
+
\dfrac{d_{j,\sigma_{ij}}}{\lambda_j}
}
\label{eq:harmonic_eq}
\end{equation}
which is the distance-weighted harmonic mean corresponding to Eq.~3.132 of \citet{azizsettari}. Defining the distance between the neighboring cell centroids as $d_{ij}=d_{i,\sigma_{ij}}+d_{j,\sigma_{ij}}$, the volumetric flow rate may be written in the form of Eq.~3.131 of \citet{azizsettari} as 
\begin{equation}
Q_{i,\sigma_{ij}}
=
\frac{A_{ij}\lambda_{\sigma_{ij}}}{d_{ij}}
(p_j-p_i).
\label{eq:face_flow_harmonic}
\end{equation}
The transmissibility associated with the shared face is therefore defined as
\begin{equation}
T_{\sigma_{ij}}
=
\frac{A_{ij}\lambda_{\sigma_{ij}}}{d_{ij}},
\label{eq:face_transmissibility}
\end{equation}
such that the two-point flux approximation can be written as 
\begin{equation}
Q_{i,\sigma_{ij}}
=
T_{\sigma_{ij}}(p_j-p_i).
\label{eq:tpfa_flux}
\end{equation}
Once $T_{\sigma_{ij}}$ has been determined, the interface pressure $p_{\sigma_{ij}}$ is no longer required and the flow rate through the face depends only on the pressures at the two neighboring cell centers \cite{azizsettari,aavatsmark2002,eymard2000,moukalled2016}.

Substitution of Eq.~\eqref{eq:tpfa_flux} into Eq.~\eqref{eq:fv_balance} gives the cell centered TPFA discretization
\begin{equation}
\sum_{j\in\mathcal{N}(i)}
T_{ij}(p_j-p_i)
=
-S_i,
\label{eq:tpfa_balance}
\end{equation}
where $\mathcal{N}(i)$ denotes the set of control volumes sharing an interior face with $\Omega_i$.

For a prescribed pressure, or Dirichlet, boundary condition, the pressure is specified as $p=p_D$. Unlike an interior face, a boundary face has no neighboring control volume outside the domain. Instead, the prescribed boundary pressure provides the second pressure value required to evaluate the one-sided face flux. For a boundary face $\sigma_D$ belonging to control volume $\Omega_i$, the connection extends from the cell centroid $\mathbf{x}_i$ to the boundary face over the half-cell distance $d_{i,\sigma_D}$. The boundary transmissibility is
\begin{equation}
T_{\sigma_D}
=
\frac{A_{\sigma_D}\lambda_i}
     {d_{i,\sigma_D}},
\label{eq:boundary_transmissibility}
\end{equation}
The corresponding inward volumetric flow rate is
\begin{equation}
Q_{i,\sigma_D}
=
T_{\sigma_D}(p_D-p_i).
\label{eq:dirichlet_flux}
\end{equation}
The prescribed boundary pressure is treated as a known value in the
same finite volume flux balance used for internal faces.
\subsubsection{Geometric requirement of the two-point approximation}
The TPFA formulation introduced in the prior section relies on a geometric assumption concerning the orientation of neighboring cell centers relative to their shared face. For an orthogonal structured grid, the line segment connecting adjacent cell centers is perpendicular to the shared face. Eymard et al. identify this perpendicularity condition as crucial to the consistency of the cell centered finite volume approximation of a diffusion flux~\citep{eymard2000}. Similarly, \citet{moukalled2016} describe the discretization of the diffusion term in terms of the angle between the cell center connection and the face-normal direction. 

Let us define the vector connecting the neighboring cell centroids as $\mathbf{d}_{ij}$, its length as $d_{ij}$, and the corresponding unit vector as $\mathbf{e}_{ij}$, then
\begin{equation}
\mathbf{d}_{ij}
=
\mathbf{x}_j-\mathbf{x}_i,
\qquad
d_{ij}
=
\left\|
\mathbf{d}_{ij}
\right\|,
\qquad
\mathbf{e}_{ij}
=
\frac{\mathbf{d}_{ij}}{d_{ij}},
\label{eq:connection_geometry}
\end{equation}
The pressure drop used in the TPFA is the estimate of the directional derivative along this center-to-center direction,
\begin{equation}
\frac{p_j-p_i}{d_{ij}}
\approx
\nabla p\cdot\mathbf{e}_{ij}.
\label{eq:center_gradient}
\end{equation}
Considering Darcy flow through the shared face, the pressure derivative for isotropic permeability is the derivative in the face-normal direction, $\nabla p\cdot\mathbf{n}_{ij}$. The TPFA estimates the pressure gradient along the line connecting cell centers and these directions coincide only when the center-to-center vector is parallel to the face normal,
\begin{equation}
\mathbf{e}_{ij}\parallel\mathbf{n}_{ij}.
\label{eq:orthogonal_condition}
\end{equation}
Departure from orthogonality can be quantified by the angle $\theta_{ij}$ between these two unit vectors. As this angle increases, the non-orthogonal contribution to the face flux becomes larger and the robustness of the corresponding cell centered discretization decreases~\citep{moukalled2016}. Although finite volume conservation does not require orthogonality, the geometric orthogonality restriction arises from the TPFA used to evaluate face flux. For isotropic permeability, TPFA is consistent when the cell centered connection is aligned with the normal to the shared face~\citep{eymard2000,moukalled2016}. This condition is naturally satisfied on orthogonal structured grids, but may be violated when the grid is distorted from orthogonality.

\subsubsection{Unstructured Meshes: Delaunay Triangulation and Voronoi Tessellations}
The prior description of the TPFA method considered an structured grid, for which the locations and connectivity of neighboring control volumes are prescribed by the grid geometry. Geological domains are rarely structured and may contain irregular boundaries, material interfaces, faults, and regions that require localized refinement~\citep{gable1996}. Unstructured meshes provide greater flexibility by allowing computational points to be distributed according to these geometric requirements. Delaunay triangulation and Voronoi tessellations have been used for geological and reservoir flow and transport simulation meshing procedures for unstructured meshing because of their utility with individual grid points that are positioned throughout the domain with considerable flexibility~\citep{palagi1994, gable1996}. 
Consider a set of computational points, or sites, 
\begin{equation}
\mathcal{P}
=
\left\{
\mathbf{x}_i
\right\}_{i=1}^{N_p},
\qquad
\mathbf{x}_i\in\mathbb{R}^{d}.
\label{eq:mesh_sites}
\end{equation}
The location of the points are known, but their connectivity is not. In two dimensions, a triangulation connects the points with nonintersecting edges such that the interior of the convex hull is partitioned into triangular elements. Since many different triangulations can be formed from the same set of points, an addition criterion is required to determine which points should be connected. The Delaunay triangulation is used to select connectivity based on an empty-circumcircle criterion. Let $\tau_{ijk}$ denote a triangle with vertices $\mathbf{x}_i$, $\mathbf{x}_j$, and $\mathbf{x}_k$. The circumcenter $\mathbf{c}_{ijk}$ is equidistance from the three verices of the triangle, with the common distance defining the circumradius $R_{ijk}$. A triangle satisfies the Delaunay criterion when every other computational point lies on or outside this circumcircle such that no addition point lies in its interior~\citep{deberg2008, fortune2017},
\begin{equation}
\left\|
\mathbf{x}_{\ell}-\mathbf{c}_{ijk}
\right\|
\geq
R_{ijk},
\qquad
\forall\,
\ell\notin\{i,j,k\}.
\label{eq:delaunay_empty_circle}
\end{equation}
In addition to defining the triangular elements, the triangulation defines a set of Delaunay edges connecting neighboring points. A Delaunay edge between $\mathbf{x}_i$ and $\mathbf{x}_j$ is denoted as
\begin{equation}
\epsilon_{ij}
=
\overline{\mathbf{x}_i\mathbf{x}_j}.
\label{eq:delaunay_edge}
\end{equation}
The Delaunay edge provides the local connectivity of the unstructured mesh and therefore identify which computational points are potential neighbors. The Delaunay triangulation identifies which points are connected, but it does not define the control volumes surrounding the pressure points. The dual Voronoi tessellation is introduced to construct these control volumes and the faces $\sigma_{ij}$ separating neighboring points. For each point $\mathbf{x}_i$, its Voronoi cell is defined as 
\begin{equation}
\Omega_i
=
\left\{
\mathbf{x}\in\Omega:
\left\|
\mathbf{x}-\mathbf{x}_i
\right\|
\leq
\left\|
\mathbf{x}-\mathbf{x}_j
\right\|,
\quad
\forall j\neq i
\right\}.
\label{eq:voronoi_cell}
\end{equation}
Which states that the Voronoi cell $\Omega_i$ associated with point $\mathbf{x}_i$ contains every location $\mathbf{x}$ in the domain $\Omega$ that is closer to $\mathbf{x}_i$ than to any other point $\mathbf{x}_j$~\citep{palagi1994, fortune2017}.

The same points $\mathcal{P}$ used in the Delaunay triangulation are used as the generating points for the Voronoi tessellation and are known before the control volumes are constructed. However, the construction of the Voronoi grid is distinct from that of the Delaunay triangulation such that the Voronoi point does not necessarily have to coincide with the geometric centroid of the control volume that it generates. The shape of the cell $\Omega_i$ and its centroid depends on the positions of all neighboring points through Eq.~\eqref{eq:voronoi_cell}. Equality between a point $\mathbf{x}_i$ and its cell centroid may occur for particular point distributions, but it is not a requirement of the Voronoi tessellation. For instance, an asymmetric arrangement of neighboring points will generally produce an asymmetric Voronoi cell whose centroid is displaced from $\mathbf{x}_i$. This distinction allows the computational points and their pressure unknowns to be positioned independently of the centroids of the resulting control volumes~\citep{palagi1994}.

To understand the relationship between the Delaunay triangulation and Voronoi tessellation, let us consider two neighboring points $\mathbf{x}_i$ and $\mathbf{x}_j$. If the sites are connected by a Delaunay edge $\epsilon_{ij}$, their corresponding Voronoi control volumes $\Omega_i$ and $\Omega_j$ share a common face, $\sigma_{ij}=\partial\Omega_i\cap\partial\Omega_j.$ Thus, the Delaunay edge identifies a neighboring pair of points while the Voronoi face provides the finite volume face between the control volumes associated with these points~\citep{palagi1994,fortune2017}. Because a Voronoi cell is defined by proximity to its originating point $\mathbf{x}_i$, every location $\mathbf{x}$ on the face shared by two neighboring Voronoi cells is equidistant from the two corresponding points $\mathbf{x}_i$ and $\mathbf{x}_j$~\citep{fortune2017,palagi1994},
\begin{equation}
\left\|
\mathbf{x}-\mathbf{x}_i
\right\|
=
\left\|
\mathbf{x}-\mathbf{x}_j
\right\|,
\qquad
\mathbf{x}\in\sigma_{ij}.
\label{eq:voronoi_equidistant}
\end{equation}
This equidistance condition places $\sigma_{ij}$ on the perpendicular bisector of the Delaunay edge $\epsilon_{ij}$. Consequently, the Voronoi face is perpendicular to the line connecting the two points \citep{fortune2017,palagi1994}. The Delaunay connection vector $\mathbf{d}_ij$, length $d_{ij}$, and unit vector $e_{ij}$, then correspond directly to those in Eq.~\eqref{eq:connection_geometry}. The perpendicular bisecting relationship between Delaunay edge $\epsilon_{ij}$ and the Voronoi face $\sigma_{ij}$ then gives Eq.~\eqref{eq:orthogonal_condition} where $\mathbf{n}_{ij}$ is the unit normal to the Voronoi face.

The Delaunay triangulation and Voronoi tessellation therefore provide dual descriptions of the same computational point set. The Delaunay mesh specifies the neighboring pressure points and their connection geometry through $\epsilon_{ij}$, $\mathbf{d}_{ij}$, and $d_{ij}$, while the Voronoi tessellation provides the associated control volumes $\Omega_i$ and their shared faces $\sigma_{ij}$, with
\begin{equation}
A_{ij}
=
\left|
\sigma_{ij}
\right|.
\label{eq:voronoi_face_area}
\end{equation}
For cases where permeability is isotropic, the dual Delaunay-Voronoi mesh satisfies the orthogonality requirement of the TPFA approach. The Delaunay-Voronoi construction therefore provides the unstructured analog of the structured TPFA.

\subsubsection{Unstructured Meshes: K-Orthogonality}
When considering isotropic permeability, the permeability tenser within a control volume can be written as $\mathbf{K}_i=K_i\mathbf{I}$. Multiplication by $\mathbf{K}_i$ changes the magnitude of a vector but not its direction, so that the permeability-weighted face normal remains parallel to the face normal, $\mathbf{K}_i\mathbf{n}_i=k_i\mathbf{n}_i$. However, for anisotropic permeability, $\mathbf{K}_i$ is a symmetric positive-definite tensor and may modify both the magnitude and direction of the permeability-weighted face normal. This changes the direction of the pressure gradient that contributes to flow through a control volume face.

For any vector $\mathbf{a}$ and unit vector $\mathbf{e}$, $\mathbf{a}$ may be decomposed into components parallel and perpendicular to $\mathbf{e}$ according to
\begin{equation}
\mathbf{a}
=
(\mathbf{a}\cdot\mathbf{e})\mathbf{e}
+
\left[
\mathbf{a}
-
(\mathbf{a}\cdot\mathbf{e})\mathbf{e}
\right].
\label{eq:vector_decomposition}
\end{equation}
Applying Eq.~\eqref{eq:vector_decomposition} to the permeability-weighted face normal, with $\mathbf{a}=\mathbf{K}_i\mathbf{n}_{ij}$ and
$\mathbf{e}=\mathbf{e}_{ij}$, gives
\begin{equation}
\mathbf{K}_i\mathbf{n}_{ij}
=
\left[
(\mathbf{K}_i\mathbf{n}_{ij})\cdot\mathbf{e}_{ij}
\right]\mathbf{e}_{ij}
+
\left[
\mathbf{K}_i\mathbf{n}_{ij}
-
\left(
(\mathbf{K}_i\mathbf{n}_{ij})\cdot\mathbf{e}_{ij}
\right)\mathbf{e}_{ij}
\right].
\label{eq:twotermkn}
\end{equation}

To see how these two components enter the face flux, consider Eq.~\eqref{eq:exact_face_flux} using the piecewise constant permeability tensor $\mathbf{K}_i$ associated with $\Omega_i$,
\begin{equation}
Q_{i,\sigma_{ij}}
=
\frac{1}{\mu}
\int_{\sigma_{ij}}
\left(\mathbf{K}_i\nabla p\right)
\cdot\mathbf{n}_{ij}\,dA.
\label{eq:anisotropic_face_flux}
\end{equation}
Using the identity
$(\mathbf{A}\mathbf{x})\cdot\mathbf{y}
=\mathbf{x}\cdot(\mathbf{A}^{T}\mathbf{y})$
and the symmetry of the permeability tensor,
$\mathbf{K}_i^T=\mathbf{K}_i$,
\begin{equation}
\left(\mathbf{K}_i\nabla p\right)\cdot\mathbf{n}_{ij}
=
\nabla p\cdot
\left(\mathbf{K}_i\mathbf{n}_{ij}\right).
\label{eq:k_weighted_flux_direction}
\end{equation}
Substitution of Eq.~\eqref{eq:twotermkn} then gives
\begin{align}
Q_{i,\sigma_{ij}}
=
\frac{1}{\mu}
\int_{\sigma_{ij}}
\Bigg\{
&
\left[
(\mathbf{K}_i\mathbf{n}_{ij})\cdot\mathbf{e}_{ij}
\right]
\left(
\nabla p\cdot\mathbf{e}_{ij}
\right)
\nonumber\\
&+
\nabla p\cdot
\left[
\mathbf{K}_i\mathbf{n}_{ij}
-
\left(
(\mathbf{K}_i\mathbf{n}_{ij})\cdot\mathbf{e}_{ij}
\right)\mathbf{e}_{ij}
\right]
\Bigg\}\,dA.
\label{eq:anisotropic_flux_components}
\end{align}

The first term in Eq.~\eqref{eq:anisotropic_flux_components} depends on the pressure derivative along the cell-to-cell connection direction $\mathbf{e}_{ij}$ and can be approximated using the two-point pressure difference in Eq.~\eqref{eq:center_gradient}. The second term represents the contribution associated with the component of $\mathbf{K}_i\mathbf{n}_{ij}$ perpendicular to the connection direction. For isotropic permeability, $\mathbf{K}_i\mathbf{n}_i=k_i\mathbf{n}_i$, and this term vanishes when the ordinary orthogonality condition $\mathbf{e}_{ij}\parallel \mathbf{n}_{ij}$ is satisfied. More generally, for anisotropic permeability, the second term vanishes when the cell-to-cell connection is aligned with the permeability-weighted face normal such that
\begin{equation}
\mathbf{e}_{ij}
\parallel
\mathbf{K}\mathbf{n}_{ij}.
\label{eq:k_orthogonal_simple}
\end{equation}
This permeability-dependent generalization of the ordinary orthogonality condition is referred to as $\mathbf{K}$-orthogonality~\citep{aavatsmark2002,sandve2012}. When Eq.~\eqref{eq:k_orthogonal_simple} is satisfied, the directional derivative required by the anisotropic Darcy flux is aligned with the direction represented by the two-point pressure difference. Consequently, the flux through the shared face can still be expressed using only the pressures in the two neighboring control volumes, so that a TPFA can be retained even when the permeability is anisotropic~\citep{aavatsmark2002,sandve2012}.

For piecewise constant permeability, the tensors associated with the two neighboring control volumes may differ. The $\mathbf{K}$-orthogonality condition is then applied separately to the two sides of the shared interface. Following \citet{aavatsmark1998}, let $\bar{\mathbf{x}}_{ij}$ denote a dividing point on $\sigma_{ij}$. The neighboring cells are locally $\mathbf{K}$-orthogonal when 
\begin{equation}
\bar{\mathbf{x}}_{ij}-\mathbf{x}_i
\parallel
\mathbf{K}_i\mathbf{n}_{ij},
\qquad
\bar{\mathbf{x}}_{ij}-\mathbf{x}_j
\parallel
\mathbf{K}_j\mathbf{n}_{ji},
\label{eq:k_orthogonal_condition}
\end{equation}
where $\mathbf{n}_{ji}=-\mathbf{n}_{ij}$.

Equation~\eqref{eq:k_orthogonal_condition} is a geometric condition on the locations of the cell pressure points relative to the shared face. For a prescribed face normal and permeability tensor, the cell-to-interface connection must already be aligned with $\mathbf{K}_i\mathbf{n}_{ij}$ on each side of the interface. The dividing point $\bar{\mathbf{x}}_{ij}$ does not represent a displacement of the face, it identifies a point on the existing face through which the required $\mathbf{K}$-orthogonal connections pass. For an arbitrary grid and anisotropic permeability field, such a common dividing point is not guaranteed to exist. Thus, $\mathbf{K}$-orthogonality restricts the admissible grid geometry~\citep{aavatsmark1998,aavatsmark2002}.

To understand the significance of Eq.~\eqref{eq:k_orthogonal_condition}, consider a cell $\Omega_i$. Because $\mathbf{K}_i\mathbf{n}_{ij}$ is aligned with the vector from the cell pressure point $\mathbf{x}_i$ to the dividing point $\bar{\mathbf{x}}_{ij}$, it may be written as
\begin{equation}
\mathbf{K}_i\mathbf{n}_{ij}
=
\frac{
\left\|
\mathbf{K}_i\mathbf{n}_{ij}
\right\|
}{
\left\|
\bar{\mathbf{x}}_{ij}-\mathbf{x}_i
\right\|
}
\left(
\bar{\mathbf{x}}_{ij}-\mathbf{x}_i
\right).
\label{eq:k_orthogonal_direction}
\end{equation}
Taking the inner product with the pressure gradient gives
\begin{equation}
\nabla p\cdot
\left(
\mathbf{K}_i\mathbf{n}_{ij}
\right)
=
\frac{
\left\|
\mathbf{K}_i\mathbf{n}_{ij}
\right\|
}{
\left\|
\bar{\mathbf{x}}_{ij}-\mathbf{x}_i
\right\|
}
\nabla p\cdot
\left(
\bar{\mathbf{x}}_{ij}-\mathbf{x}_i
\right).
\label{eq:k_directional_gradient_intermediate}
\end{equation}
The pressure difference between the cell pressure point and the dividing point provides an approximation of the pressure change along this connection,
\begin{equation}
p_{\sigma_{ij}}-p_i
\approx
\nabla p\cdot
\left(
\bar{\mathbf{x}}_{ij}-\mathbf{x}_i
\right).
\label{eq:k_directional_pressure}
\end{equation}
Substitution into Eq.~\eqref{eq:k_directional_gradient_intermediate} then gives
\begin{equation}
\nabla p\cdot
\left(
\mathbf{K}_i\mathbf{n}_{ij}
\right)
\approx
\left\|
\mathbf{K}_i\mathbf{n}_{ij}
\right\|
\frac{
p_{\sigma_{ij}}-p_i
}{
\left\|
\bar{\mathbf{x}}_{ij}-\mathbf{x}_i
\right\|
}.
\label{eq:k_directional_gradient}
\end{equation}
Defining the one-sided distance to the dividing point as 
$d_{i,\sigma_{ij}}
=
\left\|
\bar{\mathbf{x}}_{ij}-\mathbf{x}_i
\right\|$, the corresponding one-sided volumetric flow becomes
\begin{equation}
Q_{i,\sigma_{ij}}
\approx
A_{ij}
\frac{
\left\|
\mathbf{K}_i\mathbf{n}_{ij}
\right\|
}{\mu}
\frac{
p_{\sigma_{ij}}-p_i
}{
d_{i,\sigma_{ij}}
}.
\label{eq:k_half_cell_flux}
\end{equation}
Equation~\eqref{eq:k_half_cell_flux} shows that for a $\mathbf{K}$-orthogonal connection, the effect of the anisotropic permeability tensor on the one-sided face flux is represented by the scalar quantity $\left\|\mathbf{K}_i\mathbf{n}_{ij}\right\|$. The scalar permeabilities associated with the two sides of the interface are then defined as
\begin{equation}
K_{i,\sigma_{ij}}
=
\left\|
\mathbf{K}_i\mathbf{n}_{ij}
\right\|,
\qquad
K_{j,\sigma_{ij}}
=
\left\|
\mathbf{K}_j\mathbf{n}_{ji}
\right\|.
\label{eq:k_scalar_connection}
\end{equation}
Thus, $\mathbf{K}$-orthogonality reduces the permeability contribution to the flux across a particular interface to a scalar coefficient associated with that connection~\citep{aavatsmark1998}.

Using $\lambda_{i,\sigma_{ij}}=K_{i,\sigma_{ij}}/\mu$ and $\lambda_{j,\sigma_{ij}}=K_{j,\sigma_{ij}}/\mu$, the two one-sided flux expressions have the same algebraic form as the isotropic half-cell relation in Eq.~\eqref{eq:half_cell_flux}. The difference is that the scalar permeability on each side now represents the contribution of the anisotropic tensor in the direction required by the
$\mathbf{K}$-orthogonal connection rather than an isotropic permeability $K_i$ or $K_j$.

Continuity of flux at the dividing point may be treated in the same manner as in the isotropic derivation. Eliminating $p_{\sigma_{ij}}$ gives the distance-weighted harmonic combination in Eq.~\eqref{eq:harmonic_eq}, with $\lambda_i$ and $\lambda_j$ replaced by $\lambda_{i,\sigma_{ij}}$ and $\lambda_{j,\sigma_{ij}}$, respectively, and can be substituted into the transmissibility defined in Eq.~\eqref{eq:face_transmissibility}. This is equivalent to the harmonic combination of the two one-sided transmissibilities derived for $\mathbf{K}$-orthogonal grids by \citet{aavatsmark1998}. So, when the grid satisfies the $\mathbf{K}$-orthogonality condition, the anisotropic Darcy flux retains the same two-point form previously derived,
\begin{equation}
Q_{i,\sigma_{ij}}
=
T_{\sigma_{ij}}
\left(p_j-p_i\right).
\label{eq:k_tpfa_flux}
\end{equation}

The isotropic formulation is recovered as a special case of this result. When $\mathbf{K}_i=K_i\mathbf{I}$, the permeability-weighted face normal becomes $\mathbf{K}_i\mathbf{n}_{ij}=K_i\mathbf{n}_{ij}$. Because
$\mathbf{n}_{ij}$ is a unit vector, the one-sided scalar coefficient reduces to 
$K_{i,\sigma_{ij}}
=
\left\|
\mathbf{K}_i\mathbf{n}_{ij}
\right\|
=
K_i$.
At the same time, the $\mathbf{K}$-orthogonality requirement
$\mathbf{e}_{ij}\parallel\mathbf{K}_i\mathbf{n}_{ij}$
reduces to the ordinary orthogonality condition $\mathbf{e}_{ij}\parallel\mathbf{n}_{ij}$. Both the geometric requirement and the scalar permeability contribution reduce directly to those used in the isotropic TPFA formulation developed previously, showing that the isotropic case is recovered as a special case of the $\mathbf{K}$-orthogonal formulation.

\section{Global flow bias derivation}\label{si:gfbd}
For a fixed imposed pressure difference $\Delta P$ and characteristic domain length $L$, the two models may be written in terms of their effective hydraulic conductivities as

\begin{equation}
    Q_D = -K_D\frac{\Delta P}{L},
    \label{eqap:dfn_global_flow}
\end{equation}
and
\begin{equation}
Q_G =
-K_G\frac{\Delta P}{L},
\label{eqap:graph_global_flow}
\end{equation}

where $K_D$ and $K_G$ denote the corresponding domain-scale effective hydraulic conductivities.

A corrected graph conductivity $K_G^\prime$ is sought such that

\begin{equation}
Q_D
=
-K_G^\prime
\frac{\Delta P}{L}.
\label{eqap:corrected_graph_global_flow}
\end{equation}

Dividing Eq.~\eqref{eqap:corrected_graph_global_flow} by Eq.~\eqref{eqap:graph_global_flow} gives

\begin{equation}
\frac{Q_D}{Q_G}
=
\frac{K_G^\prime}{K_G},
\label{eqap:flow_conductivity_ratio}
\end{equation}

and therefore

\begin{equation}
K_G^\prime
=
\frac{Q_D}{Q_G}K_G.
\label{eqap:corrected_graph_conductivity}
\end{equation}

The corresponding analytical permeability-scaling factor is

\begin{equation}
\alpha_0
=
\frac{Q_D}{Q_G}.
\label{eqap:analytical_permeability_bias_factor}
\end{equation}

In the numerical implementation $\alpha_0$ is treated as an analytical initial estimate and is verified by rerunning the graph model with the scaled permeability field. Small departures from linearity may arise from solver tolerances, unit conversions through the cubic law, or implementation details of how boundary conditions and intersection nodes are handled. If the flow rate obtained using $\alpha_0$ does not satisfy the prescribed numerical tolerance, the correction factor is refined numerically. Because the graph solve is computationally cheap, the final correction factor $\alpha^*$ can be obtained by directly root-solving for the value that matches the DFN boundary flow.

\begin{equation}
f(\alpha)
=
Q_G(\alpha k_f)-Q_D,
\label{eq:bias_residual}
\end{equation}

where $\alpha$ denotes a trial permeability scaling factor. We seek the value $\alpha_0$ satisfying

\begin{equation}
f(\alpha_0)=0.
\label{eq:bias_root}
\end{equation}

Thus, $\alpha_0$ denotes the analytical estimate obtained from Equation \ref{eqap:analytical_permeability_bias_factor} and $\alpha_0$ denotes the final numerically validated correction factor. When the graph response is exactly linear (within numerical tolerance), $\alpha_0 = \alpha_0$; otherwise, $\alpha_0$ provides the initial estimate for the numerical root-finding procedure. The resulting permeability field is then

\begin{equation}
k_f^{\ast}
=
\alpha_0 k_f.
\label{eq:corrected_graph_permeability}
\end{equation}
\bibliographystyle{cas-model2-names}
% \bibliographystyle{elsarticle-num}

\bibliography{cas-refs}